\documentclass[5p,times,twocolumn,numafflabel,nopreprintline]{elsarticle}

\usepackage{flushend}
\AtBeginDocument{\setlength{\hoffset}{3mm}\AddToHookNext{shipout/after}{\global\hoffset=0pt}}
\usepackage{amsmath,amsthm,amssymb,booktabs,tabularx,graphicx,microtype,xcolor,xurl,colortbl,needspace,hyperref}
\definecolor{sea}{HTML}{006E68}
\definecolor{navy}{HTML}{173F68}
\hypersetup{colorlinks,allcolors=navy,pdfauthor={Hung-Nghiep Tran},pdftitle={Robust Reward Scheduling under Endogenous Participation: Hyperbolic Sharing and an Application to Bitcoin}}
\makeatletter
\let\ps@pprintTitle\ps@plain
\let\paragraph\elsparagraph
\if@twocolumn
\newcommand{\titlebreak}{\linebreak[2]\space}
\else
\newcommand{\titlebreak}{\space}
\fi
\makeatother
\newtheorem{theorem}{Theorem}
\newtheorem{cor}{Corollary}
\newtheorem{prop}{Proposition}
\newcommand{\insight}[2]{\par\smallskip\noindent\begingroup\setlength{\fboxsep}{6pt}\colorbox{sea!6}{\parbox{\dimexpr\linewidth-2\fboxsep\relax}{\raggedright\textbf{\color{sea}#1}\enspace #2}}\endgroup\par\smallskip}
\begin{document}
\begin{frontmatter}
\title{Robust Reward Scheduling under Endogenous Participation:\titlebreak{}Hyperbolic Sharing and an Application to Bitcoin}
\author[uit,vnu]{Hung-Nghiep Tran}
\ead{nghiepth@uit.edu.vn}
\address[uit]{University of Information Technology, Ho Chi Minh City, Vietnam}
\address[vnu]{Vietnam National University, Ho Chi Minh City, Vietnam}
\begin{abstract}
A community may split recovered assets between finders and a common reserve. Larger rewards can accelerate recovery but reduce funding per claim. Early recoveries may attract participants or deplete future opportunities. Classical pricing models often derive optimal schedules from assumptions about demand. We approach the problem in reverse. Given a reward schedule, we derive a sharp threshold for how strongly past recoveries can increase future opportunities. Up to this threshold, a competing schedule must raise less for the reserve if it never trails in cumulative recovery, leads at some point and reaches the same final volume. When participation is proportional to the reward share, the hyperbolic sharing rule uniquely maximizes this threshold in continuous time among schedules that decline immediately from full payment to a fixed final share. Its reserve-to-claimant ratio increases linearly. A pooling algorithm maximizes nominal funding under robustness and recovery constraints. A convex program bounds potential gains beyond the threshold. In a four-year model, the hyperbolic rule achieves 97.93\% of optimal funding at its original recovery volume. Pooling reveals when alternative schedules offer substantial gains. The framework provides a quantitative basis for evaluating alternative sharing rules for legacy claims during Bitcoin's proposed post-quantum migration.
\end{abstract}
\begin{keyword}
Reward scheduling \sep robust efficiency \sep revenue sharing \sep dynamic pricing \sep Bitcoin \sep post-quantum migration
\end{keyword}
\end{frontmatter}
\raggedbottom
\typeout{Body baseline: \the\baselineskip}
\section{Introduction}

Consider a community trying to recover lost assets. Searching takes effort, so the community lets each finder keep a share of the value recovered. The rest goes into a common reserve. A larger reward can encourage earlier recovery but leaves less for the reserve per claim. Could another reward schedule recover the same total value sooner while raising just as much?

Even if the response to today's reward is known, each success may attract new participants while leaving fewer assets to find. The community must choose a schedule before it knows which effect will dominate.

We study a finite pool of claims. Each recovery corresponds to the \emph{settlement} of a claim. The claimant receives the share in force on the settlement date. We call the effect of past settlements on the rate of future opportunities \emph{participation feedback}.

Compare two schedules in the same environment that settle the same total value by a deadline. One is \emph{faster} if it leads in cumulative settlement at some date and never falls behind. If it also raises at least as much, the designer can improve timing without sacrificing funding. We ask \emph{how much positive feedback can a given schedule tolerate before such an improvement becomes possible?}

Bitcoin's proposed post-quantum migration illustrates the stakes \citep{upgrade,bip361}. After a grace period and any stronger recovery procedures, some legacy outputs may have several possible claimants whose signatures give no way to identify the prior owner. A freeze can exclude returning owners. Unrestricted redemption can award the full value to another signer. For the residual claims a community elects to honor, a third option is to divide redeemed value between the signer and a reserve for future miners. Existing proposals include a declining entitlement \citep{decay} and a fixed claimant ceiling of one quarter \citep{pwlr}. A higher deduction on each claim can leave the reserve with less if too few claims settle.

\paragraph{One additional reserve share per period.}
Give the claimant one share and add one share for the reserve per period. After $k$ periods the claimant receives $1/(k+1)$ of the value. The allowance halves over the first period but stays positive at every finite date (Fig.~\ref{fig:mechanism}).

Why should equal increments protect the schedule? When participation is proportional to the reward, the weakest interval is the one where the reserve-to-claimant ratio increases most slowly. A rival can concentrate its lead there and exploit the extra opportunities created by early settlement. Once rewards start falling, a steeper increase elsewhere offers no protection in that interval. With the end of full payment and the final share fixed, spreading the increase evenly gives the strongest guarantee.

\paragraph{Two comparisons at the same final volume.}
To measure the cost of simplicity, we ask how much more a robust schedule could raise if settlement may temporarily fall behind. To measure the cost of underestimating feedback, we ask how much a faster rival could gain if it must keep pace throughout.

\paragraph{Contributions.}
\begin{enumerate}
\item \textbf{A sharp feedback threshold.} We characterize exactly when every acceleration costs funding across a class of time-varying opportunity laws. With linear participation and immediate decline from full payment, hyperbolic sharing uniquely maximizes feedback tolerance in continuous time. The result holds both at a fixed final reward and at a fixed settlement target in a nominal environment. A change of variable extends the characterization to nonlinear responses.
\item \textbf{The cost of a simple schedule.} For $K$ settlement targets, our pooling algorithm uses at most $2K-1$ scalar block solves. Even when state transitions do not commute, it finds the pointwise least cumulative path among robust schedules meeting the targets and thus maximizes nominal deposits. At the continuous threshold, the sampled hyperbola's funding gap per unit settled vanishes uniformly as the grid is refined.
\item \textbf{The cost of underestimating feedback.} We characterize which pairs of settlement paths a common opportunity law can generate up to scaling and limits. The resulting convex dual gives the exact supremum of a faster rival's funding gain per unit settled across environments. On a fixed grid this gain grows quadratically just beyond the schedule's threshold.
\end{enumerate}

\ifdefined\reviewcopy
\begin{figure*}[p]
\else
\begin{figure*}[!tp]
\fi
\centering
\includegraphics[width=.985\textwidth]{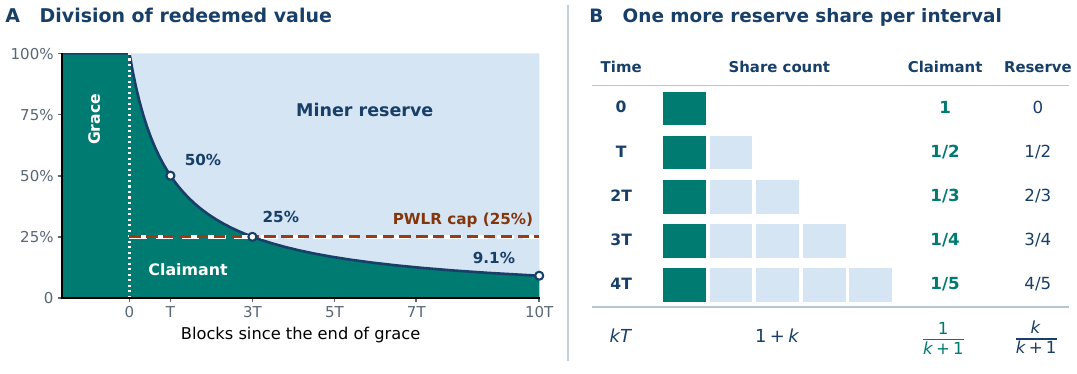}
\caption{\textbf{Bitcoin Treasure Hunt.} (A) The claimant keeps the full value during grace and at activation. A claim confirmed $t$ blocks later retains $T/(T+t)$, where $T$ is the time to equal division. The remainder enters a reserve for future miners. The claimant fraction reaches the 25\% ceiling of the PWLR proposal \citep{pwlr} at $3T$ and still equals $1/11$ at $10T$. The dashed line compares allowances alone. (B) Each row divides the same value at a different date. At $kT$, one of $k+1$ equal shares goes to the claimant and $k$ go to the reserve. Tiles count shares, so their value decreases down the rows. The rule treats all valid signers alike. Unspent outputs contribute nothing. The figure is computed from the sharing rule.}
\label{fig:mechanism}
\end{figure*}
\ifdefined\reviewcopy
\begin{table*}[p]
\else
\begin{table*}[!tp]
\fi
\caption{Legacy claim proposals as of 18 December 2026. A cap limits redemption volume. A sharing rule divides redeemed value. Figure~\ref{fig:mechanism} illustrates the last row.}
\label{tab:prior}\par\smallskip
\centering\renewcommand{\baselinestretch}{1}\small
\setlength{\tabcolsep}{4pt}\renewcommand{\arraystretch}{1.18}
\begin{tabularx}{\textwidth}{@{}>{\raggedright\arraybackslash}p{.215\textwidth}>{\raggedright\arraybackslash}X>{\raggedright\arraybackslash}X>{\raggedright\arraybackslash}X@{}}
\toprule
Proposal & Claimant allowance & Miner funding & Timing or limit\\
\midrule
Hourglass V2 \citep{hourglass} & All permitted outflow. The rest waits. & Ordinary fees only. & One P2PK input and at most 1 BTC net per block.\\
Restricted pool example \citep{armchair} & Up to 10\% in the example. & At least 90\% enters a pool miners could draw from. & Pool withdrawals at most 0.1 BTC per block.\\
Proof-of-Decay \citep{decay,optech430} & Less with each interval after grace. & Withheld value could go to miners or be burned. & Rate of decay. Payout details remain open.\\
PWLR v0.16.0 \citep{pwlr,pwlrlist} & Up to 25\% at any date. & At least 75\% enters a reserve paying future blocks. & Redemption cap falls with cumulative volume.\\
\rowcolor{sea!8}
\textbf{Bitcoin Treasure Hunt} \newline (Fig.~\ref{fig:mechanism}) & One share, or $1/(k+1)$ at $t=kT$. At $3T$ the claimant keeps 25\%. & The reserve receives $k$ shares, or $k/(k+1)$ at $t=kT$. At $3T$ it receives 75\%. & The split changes every block after grace. A separate rate governs payouts.\\
\bottomrule
\end{tabularx}
\end{table*}

\section{Background and related work}\label{sec:prior}

\subsection{Legacy claims and miner funding}
A Bitcoin unspent transaction output (UTXO) specifies the conditions for spending its value. Introducing new spending conditions and restricting old ones are separate decisions \citep{upgrade,optech435}. Draft Bitcoin Improvement Proposal (BIP)~361 discusses a rescue procedure and identifies pay-to-public-key (P2PK) outputs as a possible case for separate treatment \citep{bip361}. Evidence of prior control could give some owners a stronger claim \citep{bulkeley}. Inactivity alone does not establish abandonment \citep{dormancy2026}.

Table~\ref{tab:prior} separates limits on the volume redeemed from rules for dividing that volume. Hourglass restricts outflow \citep{hourglass}. Other proposals assign part of redeemed value to miners \citep{ivgi,armchair} or reduce the claimant's allowance after grace \citep{decay,optech430}. The closest operational comparison is Proof-of-Work Restricted Legacy Redemption (PWLR) \citep{pwlr,pwlrlist}. Its December revision caps the claimant's allowance including fees at one quarter and releases a fraction of the reserve each block. We study how the split should change over time. A constant share fitted to match a settlement target in our experiments generally differs from PWLR's ceiling.

\subsection{Dynamic pricing and robust efficiency}
Posted rewards connect the probability of acceptance to the expected payment for a task \citep{posted,gao}. Adoption models explain how early participation can justify larger initial subsidies \citep{kalishSubsidy,bassPricing,networkPricing}. In particular, Kalish \citep[Eq.~(10) and Theorem~2]{kalish1983} studies a price $z$ with separable demand $\dot X=m(X)g(z)$. With zero discounting, price $z=1-r$ and $g(z)=1-z$, the interior pricing condition reads
\[
 -2\dot r=m'(X)r^2 .
\]
A constant positive marginal effect therefore gives a hyperbola. This classical relation suggests asking the inverse question. Given a schedule, how much feedback can it tolerate when the designer knows only an upper bound on that effect?

Robust pricing models allow demand parameters to vary within bounds \citep{adidaPerakis} or constrain changes in the demand law by relative entropy \citep{limShanthikumar} or other means \citep{zhuSun}. \citet{ahnDependent} study state-dependent demand with limited repricing. We adapt scenario-wise Pareto efficiency \citep{robustEfficiency,robustLinear,goberna,zamani}. In each environment, faster rivals must deposit less at equal volume under the same law. Theorem~\ref{th:radius} gives an exact test across time-varying laws.

\subsection{Computing the two comparisons}
Cumulative constraints occur in transmission scheduling \citep{zafer} and separable convex allocation \citep{padakandla,vidal}. Adjacent pooling exploits an averaging property of fitted blocks \citep{bestchain,genpava}. Our period cost for linear participation is $x_i^2/M_i(X_i)$, where $x_i$ is current flow and $X_i$ sums prior flows. In the diffusion model the transitions need not commute, ruling out a common transformation to translations (Supplement S2). We derive block averaging and path minimality from the order of the transitions. Comparing two schedules on the same grid complements error estimates for discretized control problems \citep{bonnans,karlsson}.

As in performance estimation \citep{pep}, interpolation reduces optimization over functions to a finite problem. We construct a single law per date supporting both paths. A backward interval test related to uniform isotonic regression \citep{stoutmax} computes the sharp bound. To our knowledge, prior work on legacy claims gives neither a feedback threshold for sharing schedules nor a bound on a faster rival's gain beyond it.

\section{Time-dependent revenue sharing}\label{sec:rule}
\subsection{A finite pool of claims}
Consider a fixed pool of claims with total face value $U_0>0$. Each unit can be settled once. In period $t$, a successful claimant receives fraction $r_t\in[0,1]$ of its value. The remainder enters a reserve for future payments. Claims still open at the horizon contribute nothing. We use \emph{retirement} to mean permanent removal of value from this pool through settlement.

For example, completing a task can transfer part of its assigned budget to the solver and the rest to a common maintenance fund. Retirement then measures completed work weighted by budget.

\subsection{Derivation of the hyperbolic sharing rule}
We choose a sharing convention before evaluating its economic consequences. Keep the claimant's share count fixed at one and add reserve shares at a constant rate. Two requirements formalize this convention before rounding.

\paragraph{Axiom 1 (invariance to splitting).}
Splitting a claim into smaller claims settled on the same date leaves the total payment unchanged. At any fixed date the payment is then additive in face value. Nonnegativity implies monotonicity and hence proportionality, so a common fraction $r(t)$ applies to every size.

\paragraph{Axiom 2 (equal increments in the sharing ratio).}
The claimant retains a positive fraction at every finite date. For any interval of length $s$, the increase in the reserve contribution per unit retained is independent of the starting date $t$. Write $k(t)=(1-r(t))/r(t)$. With full payment at activation, $k(0)=0$, and thus
\[
 k(t+s)-k(t)=k(s).
\]
Exclude the case of a permanently zero reserve share. Since $k$ is nonnegative and additive, it is nondecreasing. Let $T$ be the time to equal division, so $k(T)=1$ (extend the additive sequence linearly between integer dates). Additivity gives $k(t)=t/T$ by induction for integer dates, or by monotonicity and rational approximation in continuous time. This normalization and the two axioms uniquely give
\begin{equation}\label{eq:hyper}
 r_H(t)=\frac{T}{T+t},\qquad 1-r_H(t)=\frac{t}{T+t}.
\end{equation}

\insight{The cost of waiting falls with time.}{The first interval of delay reduces the claimant's fraction from 100\% to 50\%. The fourth reduces it from 25\% to 20\%.}

The proportional loss from waiting one more interval is
\[
 \frac{r_H(t)-r_H(t+T)}{r_H(t)}=\frac{T}{2T+t}.
\]
A positive allowance can sustain late claims only if it covers the cost of acting.

Why add shares? Adding a fixed levy in percentage points would exhaust the reward in finite time. Halving the reward each interval gives $r_E(t)=2^{-t/T}$. When both rules reach $1/2$ at $T$, the hyperbola has a steeper initial slope ($-1/T$ versus $-(\log 2)/T$). At $4T$ it still leaves $1/5$, compared with $1/16$ under exponential decay. These pointwise comparisons alone do not rank total deposits.

\paragraph{Scope.}
We take the end of grace as time zero. A common clock applies to all residual claims. We first analyze the rule for a general pool, then consider eligibility, prior owners and payments to Bitcoin miners in Section~\ref{sec:bitcoin}.

\subsection{Opportunities and participation}\label{sec:model}
Normalize the post-grace pool $U_0$ to one. Let $X(t)$ be the fraction of its value settled by time $t$, with $X(0)=0$. An opportunity at gross share $r$ induces participation $u=F(r)$. We assume that $F$ is continuous, strictly increasing and common across dates, with $F(0)=0$ and $F(1)=1$. A smaller positive maximum can be absorbed into the opportunity rate by normalizing $F$. All bounds on that rate refer to this normalization.

In continuous time, over horizon $H$, let
\begin{align}
 \dot X(t)&=M(t,X(t))u(t), \label{eq:state}\\
 Q&=\int_0^H r(t)\,dX(t),\qquad D=X(H)-Q.\label{eq:balance}
\end{align}
Here $M$ is settlement flow at full participation, $Q$ is total gross claimant payment and $D$ is cumulative deposits. The corresponding period model uses $X_{i+1}-X_i=M_i(X_i)u_i$ and $Q=\sum_i r_i(X_{i+1}-X_i)$. We study deterministic aggregate paths with immediate service. In a finite stochastic population with nonlinear $M$, substituting the mean state need not give the mean flow.

\paragraph{Reward sensitivity.}
For example, if $F$ is the distribution of a private cost $c$ per unit, an agent accepts when $c\le r$. Write $\psi$ for payment per opportunity, $P$ for marginal payment and $L$ for the marginal saving from an additional opportunity.
\begin{equation}\label{eq:psi}
 \psi(u)=uF^{-1}(u),\quad
 P(u)=\psi'(u),\quad L(u)=uP(u)-\psi(u).
\end{equation}
Assume $\psi$ is strictly convex and $C^1$ on $[0,1]$ with finite one-sided derivatives, and $C^2$ with $\psi''>0$ on $(0,1]$. With a positive density $f$, the marginal payment $P= c+F(c)/f(c)$ is the procurement virtual cost at $c=F^{-1}(u)$ \citep{posted}. For a fixed flow $x$, the required payment is $m\psi(x/m)$ when opportunities have mass $m$. Its derivative in $m$ is $-L(x/m)$. Thus an extra opportunity saves $L$ in payments at the margin. All $F(r)=r^\gamma$, $\gamma>0$, meet these assumptions.

\paragraph{What changes after a settlement?}
With independent opportunities at rate $a(t)$ per outstanding unit, $M(t,X)=a(t)(1-X)$. Settlement depletes future opportunities. A diffusion specification $M=(p+qX)(1-X)$ adds a participation effect, for instance wider awareness of a new service. Even here the relevant slope is $q-p-2qX$, which can turn negative as the pool shrinks. We use this model to test the sensitivity of a policy, without attributing a measured diffusion rate to Bitcoin.

Suppose a fraction $M_i(X)/(1-X)$ of outstanding value receives offers in period $i$. Each contact brings a new candidate with one chance to act. If the value-weighted cost distribution among contacts is $F$ after every history, acceptance at $c\le r_i$ gives flow $M_i(X)F(r_i)$ for either schedule, even with rising rewards. Repeated offers to the same candidate can induce waiting \citep{suTiming}. Supplement S3 treats persistent costs under declining offers. The guarantee excludes strategic waiting and queues.

\section{When does faster settlement cost funding?}\label{sec:continuous}

\subsection{A sharp threshold for participation feedback}
Suppose advancing a claim today raises tomorrow's settlement opportunities. An earlier claim costs more under a declining reward, but the extra opportunities can make later settlement cheaper. The threshold compares these two effects at each instant.

Fix the response $F$. For $\beta\ge0$, let $\mathcal M_\beta$ contain all continuous opportunity rates $M$ on $[0,H]\times[0,1]$ with continuous spatial derivative, $M(t,1)=0$, $M(t,x)>0$ for $x<1$, and
\[
 M_x(t,x)\le\beta .
\]
Thus $\beta$ bounds the extra opportunities per unit of additional settlement per unit time. A declining stock can give $M_x<0$ even if each remaining unit becomes easier to settle. The state stays below one over a finite horizon, since $M$ is uniformly Lipschitz in $x$ and vanishes at one.

Let the reference reward $r$ be positive and nonincreasing. Assume $u=F(r)$ is continuous and $C^1$ on each of finitely many pieces. The rival may use any measurable share $\widetilde r\in[0,1]$. Write $\Delta=\widetilde X-X$. An \emph{acceleration} in a given environment satisfies
\[
 \Delta(t)\ge0\ \text{for all }t,\qquad
 \Delta(H)=0,\qquad \Delta\not\equiv0 .
\]
Call $r$ \emph{robust at level $\beta$} if every acceleration in every $M\in\mathcal M_\beta$ has $\widetilde D<D$. The two schedules face the same environment within each comparison. Both the rival and the common final volume may vary across environments. This tests whether a rival can gain on timing without sacrificing funding. It gives no lower bound on the amount collected.

\begin{theorem}[Feedback threshold]\label{th:radius}
Along the reference path write $P(t)=\psi'(u(t))$ and $L(t)=u(t)P(t)-\psi(u(t))$. The reference is robust at level $\beta$ if and only if
\begin{equation}\label{eq:radius}
 \beta\le \mathcal B_F(r):=
 \operatorname*{ess\,inf}_{t:\,u(t)<1}
 \frac{-\dot P(t)}{L(t)} .
\end{equation}
We call $\mathcal B_F(r)$ the robustness radius. The empty infimum is $+\infty$. If the test fails, a counterexample exists at any prescribed final settlement $Y\in(0,1)$.
\end{theorem}

\begin{proof}
Strict convexity and $\psi(0)=0$ give $L>0$ at $u>0$. Set $m=M(t,X(t))$, $\widetilde m=M(t,\widetilde X(t))$ and
\[
 R=\psi(\widetilde u)-\psi(u)-P(\widetilde u-u)\ge0.
\]
The instantaneous payment difference equals
$P\dot\Delta+L(m-\widetilde m)+\widetilde m R$.
Integrating by parts at equal final settlement gives
\begin{align}
 \widetilde Q-Q
 &=\int_0^H\!\big[-\dot P\Delta+L(m-\widetilde m)
                  +\widetilde m R\big]\,dt \label{eq:ctdecomp}\\
 &\ge\int_0^H\!\big[(-\dot P-\beta L)\Delta
                  +\widetilde m R\big]\,dt .\nonumber
\end{align}
The inequality uses $\Delta\ge0$. On any initial interval with $u=1$, no rival can lead. Indeed, scalar comparison orders paths from ordered starting states whenever their controls are ordered. This follows by writing the state difference equation as a linear equation in $\Delta$ with a bounded spatial secant coefficient and forcing $m(\widetilde u-u)$. A strictly positive forcing over a set of positive measure gives a strict terminal advantage when the forcing is everywhere nonnegative. Hence $\Delta=0$ during initial full payment. Elsewhere~\eqref{eq:radius} makes the first term in the bound nonnegative. An acceleration changes participation on a set of positive measure, so the remainder integrates to a strictly positive amount. This proves $D-\widetilde D=\widetilde Q-Q>0$.

For necessity, failure of the essential-infimum test gives a violation on a set of positive measure. By continuity within a smooth piece there is an open interval with $0<u<1$ and $\dot P+\beta L>0$. Necessarily $\beta>0$. Put $A=\int_0^H u(t)\,dt$ and choose
\[
 M(x)=a+\beta x\quad(0\le x\le Y),\qquad
 a=\frac{\beta Y}{\exp(\beta A)-1}.
\]
For $x>Y$ multiply this affine expression by
$1-[(x-Y)/(1-Y)]^2$. The multiplier equals one with zero derivative at $Y$, decreases to zero at one and keeps the derivative of the product at most $\beta$. Thus the extension belongs to $\mathcal M_\beta$. The reference state satisfies
\[
 X(t)=\frac a\beta\left(\exp\left(\beta\int_0^t u(s)\,ds\right)-1\right)
\]
and reaches $Y$ at $H$. Take a smooth nonnegative nonzero function $h$ supported strictly inside the violating interval. Set $\widetilde X=X+\epsilon h$ and $\widetilde u=\dot{\widetilde X}/M(\widetilde X)$. For sufficiently small $\epsilon>0$ this is feasible, since $u$ is bounded away from both endpoints on the support and $\widetilde u-u=O(\epsilon)$ there. In particular, $\widetilde X$ stays in the affine region. The bound in~\eqref{eq:ctdecomp} is then exact, with $R=O(\epsilon^2)$, so
\[
 \widetilde Q-Q
 =-\epsilon\int_0^H(\dot P+\beta L)h\,dt+O(\epsilon^2)<0 .
\]
This acceleration raises funding.
\end{proof}

At $\beta=0$, every nonincreasing reference passes the test. A constant share strictly between zero and one has radius zero. The necessity argument uses the freedom to choose an environment from the entire class and to perturb participation locally. A failed test need not yield a profitable advance in a specified diffusion model or within a restricted menu of competitors.

\subsection{Why equal increments in the sharing ratio?}

For a linear response $F(r)=r$, $P=2r$ and $L=r^2$. Substituting in~\eqref{eq:radius} gives the design principle of this paper.
\[
 \mathcal B_F(r)=2\operatorname*{ess\,inf}_{r<1}
 \frac{d}{dt}\left(\frac{1-r}{r}\right).
\]
\insight{The slowest increase in the reserve-to-claimant ratio determines the guarantee.}{Once the levy starts, a faster increase elsewhere cannot offset a weak interval. A rival can concentrate its advance inside that interval.}

Figure~\ref{fig:threshold} holds the opening and closing shares fixed. A rule can spend most of its increase in the ratio near the beginning or near the end. In either case a rival can exploit the other end of the horizon.

\begin{figure*}[!t]
\centering
\includegraphics[width=.97\textwidth]{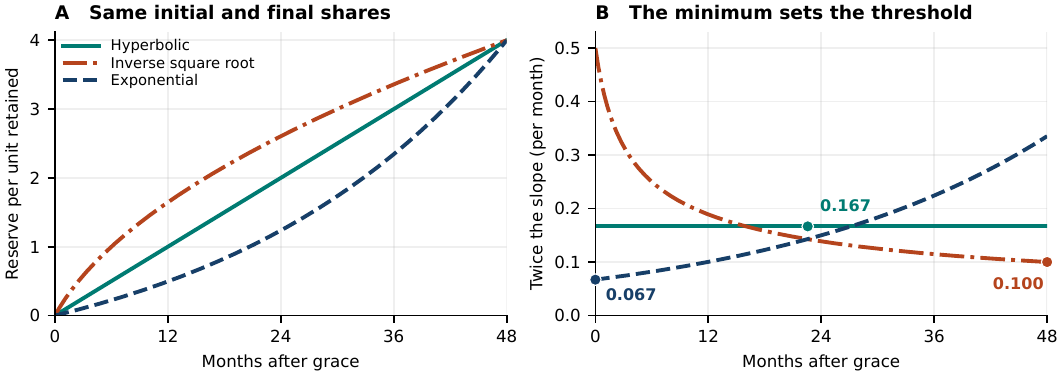}
\caption{\textbf{Why equal increments protect the whole path.} Each claimant share starts at one and falls to $1/5$ by month 48. A shows $(1-r)/r$ for $r=12/(12+t)$, $(1+t/2)^{-1/2}$ and $5^{-t/48}$. B shows twice the instantaneous slope of each curve for a linear response. Each dot marks a minimum, including the limiting value at the start for the exponential. Only the hyperbola keeps this slope constant, giving a threshold of $1/6$ per month. The endpoints match rewards. Final settlement need not be equal across these three rules.}
\label{fig:threshold}
\end{figure*}

For a general response the same argument uses a transformed ratio. Define the decreasing function
\begin{equation}\label{eq:potential}
 \Phi(u)=\int_u^1
 \frac{\psi''(v)}{v\psi'(v)-\psi(v)}\,dv,\qquad u>0.
\end{equation}
It maps $(0,1]$ onto $[0,\infty)$. Indeed, the derivative of the denominator with respect to $v$ is $v\psi''(v)$, so the integral dominates the log ratio of the denominator at one to its value at $u$, which tends to infinity as $u\downarrow0$. Writing $w(t)=\Phi(u(t))$, the test is simply $\dot w\ge\beta$ almost everywhere where $w>0$. For linear participation $w=2(1-r)/r$.

\begin{theorem}[Optimal sharing after grace]\label{th:hyper}
Require $r(0)=1$ and $r(t)<1$ for all $t>0$. For a fixed final share $r_f\in(0,1)$ the unique maximum-radius reference satisfies
\begin{equation}\label{eq:linearPhi}
 w(t)=bt,\qquad b=\Phi(F(r_f))/H .
\end{equation}
The same family uniquely maximizes the radius for a fixed terminal settlement in a specified nominal environment $M$ satisfying the regularity conditions above, with $b$ chosen to hit the target. The target must be positive and below full-reward settlement.
\end{theorem}
\begin{proof}
Since the schedule declines immediately from full payment, the test covers the entire open interval. The essential infimum of $\dot w$ cannot exceed its time average $w(H)/H$. Equality requires a constant derivative almost everywhere, proving the first claim. For the second, the path $w(t)=bt$ gives terminal settlement continuous and strictly decreasing in $b\ge0$, from full-reward settlement to zero in the limit. This follows from scalar comparison and continuous dependence on the control, since $\Phi^{-1}(bt)\to0$ for every $t>0$ as $b\to\infty$. Any reference of radius at least $b$ satisfies $w(t)\ge bt$. Its participation is therefore everywhere weakly lower, and strictly lower on an interval unless the paths coincide. Strict comparison proves uniqueness at the matched target.
\end{proof}

For $F(r)=r^\gamma$ with $\gamma>0$,
\begin{align*}
 w(t)&=\frac{\gamma+1}{\gamma}\big(r(t)^{-\gamma}-1\big),\\
 r^*(t)&=\left(1+\frac{\gamma b}{\gamma+1}t\right)^{-1/\gamma}.
\end{align*}
Optimal participation is hyperbolic for every exponent. At $\gamma=1$ the reward itself is hyperbolic with $T=2/b$. Along this path $-\dot P=bL$. Thus $b$ plays two roles. It is the constant slope of the opportunity rate in the state variable in the pricing condition of Section~\ref{sec:prior} and the largest feedback bound for which the schedule remains efficient across environments.

For fixed reward endpoints the guarantee also admits response uncertainty. At each time,
$\dot w=(\gamma+1)(-\dot r)/r^{\gamma+1}$ increases weakly with $\gamma$. On a known interval of exponents the smallest exponent therefore determines the worst radius. The hyperbolic reward maximizes this worst radius when the lower endpoint is one. If smaller exponents are possible, the maximizing shape changes.

\subsection{The funding frontier at a prescribed radius}

The fixed end of grace matters. If full payment can continue for another $s$ units of time, the same final share can be reached with $w(t)=w(H)(t-s)_+/(H-s)$, where $(x)_+=\max\{0,x\}$. Its radius grows without bound as $s\uparrow H$. A different design question remains well posed with this flexibility.

\begin{prop}[Funding at a required robustness level]\label{prop:clipped}
Fix $\beta\ge0$, a nominal $M\in\mathcal M_\beta$ and a positive terminal target below full-reward settlement. Allow a free initial share and an initial full-payment interval. Among references robust at level $\beta$ meeting the nominal target, the unique maximizer of nominal deposits is given by
\begin{equation}\label{eq:clipped}
 w^*(t)=(c+\beta t)_+ ,
\end{equation}
with $c$ chosen to meet the target.
\end{prop}
\begin{proof}
As $c$ increases from $-\beta H$ to infinity, terminal settlement decreases continuously from the full-payment outcome to zero in the limit. Strict comparison gives a unique $c$ for the target. The fitted schedule passes~\eqref{eq:radius}.

Let $\widetilde w$ describe another feasible robust schedule. If $\widetilde w>w^*$ at some time, monotonicity keeps $\widetilde w$ positive from then on. Hence $\dot{\widetilde w}\ge\beta\ge\dot w^*$ almost everywhere thereafter, so the positive difference cannot shrink. Since $\Phi^{-1}$ decreases, the rival's participation is weakly higher up to this crossing and strictly lower afterwards. If there is no crossing, equal terminal settlement forces identical controls by strict comparison.

Before the crossing, scalar comparison gives $\widetilde X\ge X^*$. On the remaining interval a strict deficit at any date would persist to $H$ by the same comparison with ordered controls. This contradicts the common target. Distinct continuous controls give distinct paths, so every distinct rival is an acceleration. Theorem~\ref{th:radius} proves strict funding optimality.
\end{proof}

For $F(r)=r$ this gives $r^*(t)=1/\max\{1,1+(c+\beta t)/2\}$. Zero required robustness yields constant sharing. At positive $\beta$, the intercept determines whether the schedule starts below full payment, starts falling immediately from one, or first pays in full for a time. The target calibrates one nominal environment. The efficiency guarantee applies separately in every admissible environment at the volume the schedule actually attains there.

\paragraph{What the hyperbola optimizes.}
Set $F(r)=r$, $\beta=2/T$ and choose the terminal volume generated by $r_H(t)=T/(T+t)$ in the nominal environment. Equation~\eqref{eq:clipped} then has $c=0$. Thus the same rule that maximizes feedback tolerance at fixed endpoints also maximizes nominal deposits at this matched target and bound, even if competitors may choose their opening reward. Changing the required bound can change the answer.

\section{The cost of using the rule on a time grid}\label{sec:discrete}

A protocol quotes a reward for a block or a time interval. The first interval can pay in full, leaving no room to speed up its claims. This boundary changes the exact robustness test. It also leads to a simple recursion for computing how much funding is attainable at a required pace.

\subsection{A sharp test on a grid}
If $h$ is the period length, the Euler model $M_i(x)=hM(ih,x)$ translates a continuous slope bound $\beta$ into $b=h\beta$. We analyze discrete maps directly, including those that do not come from a continuous process.

Consider periods $i=0,\ldots,n-1$ with $X_0=0$ and transition
\[
 \mathcal T_i(x,u)=x+M_i(x)u,\qquad X_{i+1}=\mathcal T_i(X_i,u_i).
\]
For $x<1$ assume $0<M_i(x)<1-x$, continuity, and strict increase of $\mathcal T_i$ in $x$ for each $u\in[0,1]$. Write $M_i(1)=0$. The uncertainty class contains all such environments with
\[
 M_i(y)-M_i(x)\le b(y-x)\quad(0\le x<y\le1)
\]
for a common $b\ge0$ per period. For example, the class with $b=0$ permits time variation and depletion at any rate consistent with the transition assumptions.

A nonincreasing reference $r_i\in[0,1]$ is \emph{$b$-robust} if in every such environment, every competitor that settles at least as much at each date, strictly more at some date and the same amount at $n$, deposits strictly less. The competitor need not offer declining rewards. As in Section~\ref{sec:continuous}, the two paths are compared within the same environment.

\paragraph{Measuring acceleration.}
With $Y=X_n>0$, let $\mu$ assign mass $(X_{i+1}-X_i)/Y$ to period $i$ and define $\widetilde\mu$ analogously. At equal volume, a cumulative lead means that every nonincreasing time weight values the rival's settlements at least as highly. This follows by summation by parts, with step weights giving the converse. Under this stochastic order, the one-dimensional transport identity \citep{vallender} gives
\[
 W_1(\mu,\widetilde\mu)=\frac1Y\sum_{i=1}^{n-1}\Delta_i
 =\mathbb E_{\mu}[t]-\mathbb E_{\widetilde\mu}[t].
\]
Here $\Delta_i=\widetilde X_i-X_i\ge0$. The distance is the mean number of periods gained per unit settled. If paths cross, the transport formula uses $|\Delta_i|$ and the mean difference alone cannot establish acceleration.

\begin{prop}[Discrete feedback test]\label{th:discrete}
Write $P_i=P(u_i)$ and $L_i=L(u_i)$. A reference is $b$-robust if and only if
\begin{equation}\label{eq:dcrit}
 P_{i-1}-P_i\ge bL_i\qquad
 (1\le i<n,\ u_{i-1}<1).
\end{equation}
Moreover the smallest nonnegative $c_b$ such that every acceleration in the class satisfies $(\widetilde D-D)/Y\le c_b W_1(\mu,\widetilde\mu)$ is
\[
 c_b=\max_{1\le i<n:\ u_{i-1}<1}
       [bL_i-(P_{i-1}-P_i)]_+,
\]
where $[z]_+=\max\{z,0\}$ and an empty maximum is zero.
\end{prop}
\begin{proof}
Let
$R_i=\psi(\widetilde u_i)-\psi(u_i)-P_i(\widetilde u_i-u_i)$.
Since $Q=\sum_i M_i(X_i)\psi(u_i)$, subtracting payments and collecting adjacent differences gives, for $\Delta_n=0$,
\begin{equation}\label{eq:ddecomp}
\begin{aligned}
 \widetilde Q-Q
 &=\sum_{i=1}^{n-1}(P_{i-1}-P_i)\Delta_i\\
 &\quad+\sum_{i=0}^{n-1}L_i[M_i(X_i)-M_i(\widetilde X_i)]\\
 &\quad+\sum_{i=0}^{n-1}M_i(\widetilde X_i)R_i .
\end{aligned}
\end{equation}
Indeed, the period payment at the reference equals $P_i(X_{i+1}-X_i)-L_iM_i(X_i)$, with the tangent remainder added at the competitor. Convexity gives $L_i\ge0$. For $\Delta_i\ge0$, the middle sum is bounded below by $-b\sum_i L_i\Delta_i$. If $u_{i-1}=1$, all earlier rewards were full and order preservation forces $\Delta_i=0$. Thus~\eqref{eq:dcrit} makes the first two sums jointly nonnegative. The last is strictly positive for distinct paths by strict convexity. Even when the test fails, the gain is bounded by $c_b\sum_i\Delta_i$.

For necessity, choose an environment with slope $b$ along the reference. At a date attaining $c_b>0$, increase only $X_i$ by $\epsilon$. The resulting payment change is $(P_{i-1}-P_i-bL_i)\epsilon+o(\epsilon)<0$. Since $YW_1=\epsilon$, the ratio of gain to $YW_1$ tends to $c_b$. Supplement S2 verifies feasibility and gives the continuous counterpart.
\end{proof}

For a restricted parametric family this test can be conservative. With linear participation it reduces to $2(r_{i-1}-r_i)\ge b r_i^2$ after the full-reward prefix. For $r_i=T/(T+i)$ and $n\ge3$, the largest admissible $b$ is
\[
 \min_{2\le i<n}\frac{2(r_{i-1}-r_i)}{r_i^2}
 =\frac{2}{T}\frac{T+n-1}{T+n-2},
\]
where $T$ is measured in periods.

\subsection{The best robust schedule at a given target}
A grid changes both the test and the best schedule. To measure what a protocol gives up by sampling the hyperbola, we need a benchmark that can choose every reward separately. We allow interim progress requirements as well as a terminal target. The benchmark may fall behind the hyperbola whenever the targets permit it.

Since $P$ is strictly increasing and $L$ is nondecreasing, define the continuous nondecreasing map
\begin{equation}\label{eq:robuststep}
 G(v)=P^{-1}\!\left(\min\{P(1),P(v)+bL(v)\}\right).
\end{equation}
It satisfies $G(v)\ge v$. Proposition~\ref{th:discrete} says exactly that $u_{i-1}\ge G(u_i)$ at every step, including saturation. For $F(r)=r^\gamma$, equality in the recursion translates to
\begin{equation}\label{eq:powerstep}
 r_{i-1}=\min\left\{1,r_i+\frac{b}{\gamma+1}r_i^{\gamma+1}\right\}.
\end{equation}

Define a family of profiles on the entire horizon by setting $f_{n-1}(v)=v$ and $f_{i-1}(v)=G(f_i(v))$. One scalar $v\in[0,1]$ determines all participation levels in a profile. A block uses the restriction of a profile to its dates. Using the same time origin for every block makes their parameters comparable even if some early rewards saturate.

Fix a nominal environment in the uncertainty class. Given $0=k_0<\cdots<k_K=n$, impose $X_{k_j}\ge Y_j$ for $j<K$ and $X_n=Y_K$. Take $0=Y_0\le\cdots\le Y_K$, replacing redundant interim bounds by their running maximum and rejecting any above $Y_K$. Full payment in period zero can be required by including the mark $(1,M_0(0))$.

For a block $[k_a,k_j)$, start from $Y_a$ and propagate $\mathcal T_i$ with $u_i=f_i(v)$. Its \emph{level} $v_{aj}$ is the least $v$ reaching at least $Y_j$ at $k_j$, or $+\infty$ if none exists. Continuity and monotonicity give exact endpoint equality at every finite level, including zero. Choosing the least level resolves ties on a flat part of the endpoint map.

\paragraph{Block pooling.}
If the right block requires a higher level, simply joining the two profiles can violate the backward inequality. The two intervals can instead share a profile, allowing some settlement to occur ahead of the intermediate target. We implement this idea with a stack. Let $\mathrm{Fit}(a,j)$ return the block $(a,j,v_{aj})$ and write $L,R$ for the last two blocks in left-to-right order.

\par\smallskip\noindent
\begin{minipage}{\linewidth}
\hrule\smallskip
\small\raggedright
\textbf{Algorithm 1. Robust reward scheduling}\\
\textbf{Input} \enspace Nominal transitions, $G$ and marks $(k_j,Y_j)_{j=0}^K$\\
$S\gets$ empty stack\\
\textbf{for} $j=1,\ldots,K$ \textbf{do}\\
\hspace*{1em}push $\mathrm{Fit}(j-1,j)$ onto $S$\\
\hspace*{1em}\textbf{while} $|S|\ge2$ and $v_L\le v_R$ \textbf{do}\\
\hspace*{2em}pop $R=(c,j,v_R)$ and then $L=(a,c,v_L)$\\
\hspace*{2em}push $\mathrm{Fit}(a,j)$ onto $S$\\
\hspace*{1em}\textbf{if} the top level is infinite \textbf{then return} infeasible\\
\textbf{for each} $(a,j,v)$ in $S$ \textbf{do}\\
\hspace*{1em}set $r_i=F^{-1}(f_i(v))$ for $k_a\le i< k_j$\\
\textbf{return} $(r_0,\ldots,r_{n-1})$\par
\smallskip\hrule
\end{minipage}
\par\smallskip

\begin{figure*}[!t]
\centering
\includegraphics[width=.97\textwidth]{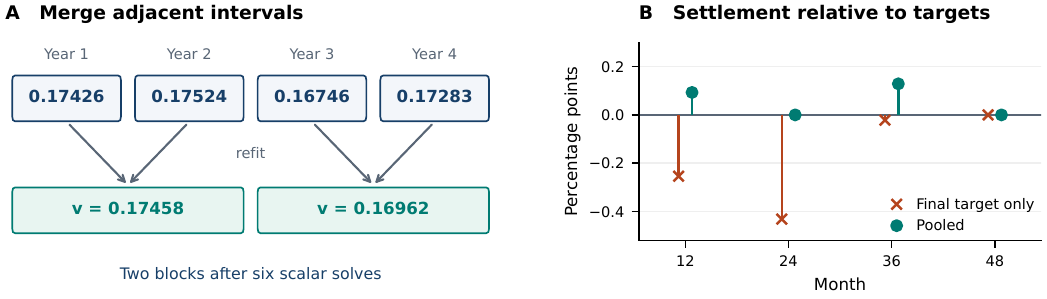}
\caption{\textbf{Why four target dates require only two blocks.}
For $M_i(x)=.05(1-x)$, $F(r)=r$ and $b=1/6$, require settlement of at least 23, 36 and 44\% at months 12, 24 and 36 and exactly 50\% at month 48. The opening reward is free. (A) Each upper box gives the profile level fitted between consecutive targets. Levels use a common horizon, so the two increases require merges. Refitting each pair yields decreasing levels. (B) Each point is cumulative settlement minus its target, in percentage points of opening value. The terminal-only optimum misses all three interim targets. Pooling meets the bounds at months 24 and 48 exactly and exceeds the other two.}
\label{fig:pooling}
\end{figure*}

In Fig.~\ref{fig:pooling}, the first year's level $.17426$ is below the second's $.17524$. A single level $.17458$ for the first two years reaches $36\%$ at month 24 and $23.093\%$ at month 12. The level indexes a profile. Actual rewards decline within each block.

\begin{theorem}[Robust funding frontier]\label{th:pool}
For feasible targets, block pooling gives the unique nominal deposit maximizer among $b$-robust schedules. Its cumulative settlement is pointwise least among these schedules. It uses at most $2K-1$ scalar block solves.
\end{theorem}
\begin{proof}
\emph{Block levels.} For $a<c<j$ the levels satisfy the averaging property used in generalized pooling \citep{genpava},
\[
 \min(v_{ac},v_{cj})\le v_{aj}\le\max(v_{ac},v_{cj}).
\]
Indeed, any level below both misses $Y_c$ and would miss $Y_j$ even starting the second block at $Y_c$. State order gives the lower bound. The larger level, when finite, reaches at least $Y_c$ and hence at least $Y_j$. An infinite upper bound is automatic. In particular, merging when $v_{ac}\le v_{cj}$ never lowers the left level.

\emph{Feasibility.} Induct on the number of marks processed. Before inserting mark $j$, the stack has strictly decreasing finite levels, meets every earlier bound and hits every block endpoint exactly. This holds trivially for the empty stack. Insertion changes only a suffix. If the new suffix absorbs old blocks, its last merge gives it a level at least as high as that of the leftmost absorbed block, hence at least as high as every absorbed level. The common maps $f_i$ therefore give weakly higher participation at each old date in the suffix. From the unchanged starting state, all earlier bounds remain satisfied.

For a finite suffix level the new endpoint is exact by continuity, also when no merge occurs. An infinite level forces another merge if any block remains to its left. If it reaches the origin, even $v=1$ (full participation throughout) misses the new mark, proving infeasibility. Otherwise the stack again has strictly decreasing levels. Within each block the backward constraint holds with equality. Across blocks of levels $v_L>v_R$ it follows from
$f_{i-1}(v_L)\ge f_{i-1}(v_R)=G(f_i(v_R))$.
This includes ties in actual participation caused by saturation.

\emph{Least path.} On a fitted block of level $v$, any feasible robust rival starts and ends at or above the fitted state. A first deficit $\widetilde X_{i+1}<X_{i+1}$ requires $\widetilde u_i<f_i(v)$ by transition monotonicity. This strict control inequality persists by induction. Indeed, if the next date is in the block, $\widetilde u_{i+1}\ge f_{i+1}(v)$ would imply
$\widetilde u_i\ge G(\widetilde u_{i+1})\ge f_i(v)$.
Strict state order and persistently lower participation would carry the deficit to the endpoint, a contradiction.

Distinct schedules give distinct paths because $M_i>0$ along each path and $F$ is strictly increasing. Every other feasible robust schedule thus accelerates settlement relative to the fit. Proposition~\ref{th:discrete} gives strict funding optimality in the nominal environment. Each of the $K$ insertions and at most $K-1$ merges uses one block solve.
\end{proof}

The solve count excludes the cost of propagating states. For comparison, a direct method scans all later marks from each binding endpoint, taking the largest required level and the last maximizer. It uses up to $K(K+1)/2$ solves (Supplement S2). With unit-cost transitions and evaluations of $G$, Algorithm 1 uses $O(n+K)$ space and $O(nK\log(1/\varepsilon))$ operations for bisection to level precision $\varepsilon$, excluding extra precision to resolve ties. The theorem assumes exact comparisons.

At $b=0$ the profiles are constant and the optimal participation path is independent of the shape of $F$. For $M_i(x)=a_i(1-x)$ a block adds $\sum_i-\log(1-a_iv)$ to negative log survival. This is the familiar ascending allocation structure \citep{padakandla,vidal}, with adjacent slope pooling for constant $a_i$ \citep{busing}. The proof above uses only order preservation for path minimality. In particular, at $b=0$ the least-path construction still works when opportunities grow with settlement, although its funding guarantee then need not hold.

\subsection{How much funding does the hyperbola forgo?}\label{sec:gap}

Use the sampled rule's terminal settlement $Y_h$ as the target on each grid. This keeps the comparison fair within a grid while allowing $Y_h$ to vary with the step size. A bar denotes the sample and a star the optimizer. Write $x_i=X_{i+1}-X_i$.

\begin{prop}[Funding gap at matched settlement]\label{th:gap}
Let $F(r)=r$, $nh=H$, $n\ge2$, $\lambda=h/T>0$ and $b=2\lambda$. Sample $\bar r_i=1/(1+i\lambda)$. Either leave the opening reward free ($j=0$) or require full payment in period zero ($j=1$). For every admissible nominal environment, the maximum robust deposit at $X_n=Y_h=\bar X_n$ satisfies
\begin{equation}\label{eq:gap}
 0\le\frac{D^*-\bar D}{Y_h}
 \le [1+(n-1)\lambda](n-1-j)\lambda^2 .
\end{equation}
The bound remains valid with any interim lower targets met by the sample.
\end{prop}

\begin{proof}
The sample passes Proposition~\ref{th:discrete}. First omit interim targets. With a free opening, the fit starts from $X_0=0$. With a fixed opening, both schedules start the remaining problem from $X_1=M_0(0)$. In either case Theorem~\ref{th:pool} fits one block on $j,\ldots,n-1$. Its rewards are positive because a zero terminal parameter would settle none of the required remaining volume. Put $y_i=1/r_i^*$. By~\eqref{eq:powerstep}, for $i>j$,
\[
 y_i-y_{i-1}\le\frac{\lambda}{1+\lambda r_i^*}<\lambda ,
\]
with equality in the first inequality unless capped. If $r_j^*=1$, then $y_j=1\le 1+j\lambda$. For $j=0$ the optimum would pay the same opening share and strictly more thereafter. For $j=1$ it would already pay more at $j$. Both contradict equal terminal settlement by strict state comparison. Thus no cap binds on the fitted block.

Set $e_i=y_i-(1+i\lambda)$. The uncapped recursion gives
\[
 0<e_{i-1}-e_i=\frac{\lambda^2 r_i^*}{1+\lambda r_i^*}\le\lambda^2 \quad(i>j).
\]
The errors must straddle zero or vanish identically, since an ordering of rewards with any strict difference would order terminal settlements strictly. Hence $|e_i|\le\epsilon=(n-1-j)\lambda^2$.

For this comparison the sample is the faster path. By path minimality $\Delta_i=\bar X_i-X_i^*\ge0$, with $\Delta_j=0$. Since $1-r_i^*/\bar r_i\le\epsilon$, subtracting transitions gives
\[
 \Delta_{i+1}\le(1+2\lambda r_i^*)\Delta_i+\epsilon\bar x_i .
\]
For $i>j$, $1+2\lambda r_i^*\le(1+\lambda r_i^*)^2=(r_{i-1}^*/r_i^*)^2$. The ratios telescope, giving $\Delta_i\le\epsilon Y_h/(r_{i-1}^*)^2$ for $i>j$. Summing by parts at equal endpoints yields
\begin{align*}
 D^*-\bar D
 &=\sum_i(\bar r_i-r_i^*)\bar x_i\\
 &\quad+\sum_{i>j}(r_{i-1}^*-r_i^*)\Delta_i .
\end{align*}
The first sum is at most $\epsilon Y_h$ and each term of the second at most $\lambda\epsilon Y_h$ by~\eqref{eq:powerstep}. Adding interim targets can only reduce the optimum while retaining the sample.
\end{proof}

For fixed $H,T$, the bound is $O(h)$ uniformly over admissible environments. It can be loose on coarse grids. With $n=48$, $j=1$ and $\lambda=1/12$ it is $1.571$, exceeding even the trivial bound of one. We therefore compute the monthly optimum directly in Section~\ref{sec:eval}.

\paragraph{What determines the rate?}
With only the terminal target and the chosen opening convention, let $s_i$ be the secant slope of $M_i$ between $X_i^*$ and $\bar X_i$ (set $s_i=b$ at equality). Substitution in~\eqref{eq:ddecomp} gives the exact gap
\begin{equation}\label{eq:splitgap}
\begin{aligned}
 D^*-\bar D
 &=\sum_{i>j}(b-s_i)(r_i^*)^2\Delta_i\\
 &\quad+\sum_{i\ge j}M_i(\bar X_i)(\bar r_i-r_i^*)^2 .
\end{aligned}
\end{equation}
The first sum prices the sample's settlement lead at the unused feedback allowance. The second measures the curvature cost of changing rewards. Both are nonnegative. At fixed $H,T$ the second is $O(Y_h h^2)$ because rewards differ by $O(h)$ and $\sum_i M_i(\bar X_i)\le Y_h(1+H/T)$.

With no interim targets after the opening, suppose $M_i/h=M(ih,\cdot)+O(h)$ uniformly in $C^1$, where $M$ is twice continuously differentiable and positive along the limiting path. Write $s(t)=M_x(t,X(t))$ along the limiting path and $\beta=2/T$. Supplement S1 derives a scaled lead $Z(t)$, positive for $0<t<H$, such that $\Delta_i=hZ(ih)+O(h^2)$. Thus
\[
 D^*-\bar D=h\int_0^H(\beta-s(t))\bar r(t)^2 Z(t)\,dt+O(h^2),
\]
where $\bar r(t)=T/(T+t)$. S1 gives the precise hypotheses, proves the matching lower bounds and treats nonlinear responses and unequal steps.

Under these smoothness and positivity conditions, the gap is first order if feedback falls below the bound anywhere along the limiting path. If it attains the bound throughout, the curvature cost makes the gap second order.

\subsection{The cost of robustness at a matched target}\label{sec:eval}
We use a deterministic depletion model to separate the cost of protecting against feedback from the cost of implementing that protection with a simple formula. The parameters illustrate these effects. They are not estimates for Bitcoin.

Take 48 monthly periods, $M_i(x)=.05(1-x)$ and $F(r)=r$. The hyperbola $r_i=12/(12+i)$ settles $63.1709\%$ of the opening pool. Its continuous threshold is $1/6$ per month. On the monthly grid its sharp threshold is slightly higher, $59/348$. Match its full first reward and final volume. Algorithm~1 maximizes nominal deposits over robust schedules, yielding $D^*(b)$. As $b$ increases, the feasible sets shrink. Hence the ratio $\bar D/D^*(b)$ can only increase weakly while the sample remains feasible and $D^*(b)>0$.

\insight{A stricter requirement narrows the choice.}{At $b=1/6$, the hyperbola deposits $26.4667\%$ of opening value against an optimum of $27.0271\%$, retaining $97.93\%$. Retention rises to $98.79\%$ at the sharp monthly threshold and falls to $75.73\%$ at $b=0$. Only the benchmark changes.}

An acceleration must keep pace at every date. A lower mean settlement time alone is insufficient. For example, another robust schedule at $b=1/6$ reduces mean settlement time from $13.477$ to $13.450$ months and raises deposits from $26.467\%$ to $26.605\%$. It trails the hyperbola at month 12 but leads at month 24 (Supplement S2).

Adding the hyperbola's own quarter-end progress as lower bounds raises retention at $b=1/6$ to $99.98\%$ (a $0.0065$ point gap). These targets favor paths close to the sample. We therefore also test a calendar chosen independently of it.

\begin{table}[!tbp]
\centering\renewcommand{\baselinestretch}{1}\small
\caption{Funding frontier. Final, Qtr. and Annual report maximum deposits as percentages of opening value. The first group matches the hyperbola's first reward and final volume, with Qtr. adding quarterly targets. Retained is $100\bar D/D^*(b)$ using only the first group's final target and opening reward. At $.20$ the hyperbola is infeasible. The external group uses a free opening and 50\% final settlement. Annual adds the three interim targets in Fig.~\ref{fig:pooling}.}
\label{tab:funding}
\setlength{\tabcolsep}{2pt}\begin{tabular*}{\linewidth}{@{\extracolsep{\fill}}lrrrrr@{}}
\toprule
 &\multicolumn{3}{c}{Matched volume}&\multicolumn{2}{c}{External target}\\
\cmidrule(lr){2-4}\cmidrule(l){5-6}
$b$ & Final & Qtr. & Retained & Final & Annual\\
\midrule
0 &34.9496&26.5433&75.73&35.6632&33.2149\\
.08 &32.4802&26.5193&81.49&34.8478&33.1161\\
.12 &30.3531&26.5004&87.20&34.1588&33.0361\\
\rowcolor{sea!8}$1/6$&27.0271&26.4731&97.93&33.1014&32.8706\\
$59/348$&26.7905&26.4713&98.79&33.0270&32.8428\\
.20 &24.2232&24.2232&n/a&32.1685&32.1685\\
\bottomrule
\end{tabular*}
\end{table}

\paragraph{Independent progress targets.}
In the last two columns of Table~\ref{tab:funding}, annual targets cost $2.45$ points at $b=0$. At $1/6$, pooling reduces the four intervals to two blocks (Fig.~\ref{fig:pooling}) and the cost to $0.23$ points. At $.20$ the terminal-only solution already meets all interim bounds.

\paragraph{Numerical verification.}
The stack agreed with direct block scans to $10^{-10}$ in rewards on 2,400 random and 780 grid instances. In a local numerical check, the best SLSQP solution over 48 rewards matched pooled deposits within $10^{-9}$ for all 24 cases in Table~\ref{tab:funding} and six positive-feedback cases. Supplements S3 and S4 report tests of path ordering, solver tolerances and scaling.

\subsection{When the designer sets the volume first}\label{sec:targets}
The $97.93\%$ comparison uses the volume generated by $T=12$. Now fix $Y$ separately and refit $T$ over 48 months at $b=1/6$. We vary initial feedback $q-.05$ in $M_i(x)=(.05+qx)(1-x)$.

\begin{table}[!tbp]
\centering\renewcommand{\baselinestretch}{1}\small
\caption{Share of optimal nominal deposits retained by the hyperbola at $b=1/6$. Both schedules open at full payment with no further interim targets. Above $Y_{\max}$ the fitted hyperbola fails the feedback test (n/a). The robust optimum exists in all nine cases.}
\label{tab:targets}
\setlength{\tabcolsep}{3pt}
\begin{tabular*}{\linewidth}{@{\extracolsep{\fill}}lrrrr@{}}
\toprule
 & &\multicolumn{3}{c}{Retained (\%) at target $Y$}\\
\cmidrule(l){3-5}
$q$ & $Y_{\max}$ (\%) & $25\%$ & $50\%$ & $75\%$\\
\midrule
0 &63.48&85.61&83.29&n/a\\
.10 &86.44&88.62&85.35&86.96\\
.15 &93.08&89.68&86.68&85.72\\
\bottomrule
\end{tabular*}
\end{table}

Increasing $T$ raises volume but lowers the threshold $2(T+47)/[T(T+46)]$. Its value at $T_{\max}=12.206$ months is $1/6$. The resulting volume ceiling varies with $q$ (Table~\ref{tab:targets}).

Under depletion ($q=0$), settling half the pool requires $T=6.055$. At month one the hyperbola pays $85.83\%$ against the optimum's $46.61\%$. The optimum shifts settlement to later months and collects more. To settle $75\%$, the hyperbola needs $T=25.414$, beyond the limit. With nine or fewer full periods, robust settlement cannot exceed $74.90\%$. Full payment for the first ten periods is necessary, and the optimum uses exactly ten (Supplement S4.1). At $q=.10$ and $.15$ the hyperbola can settle $75\%$ within the limit.

\insight{One parameter sets both volume and feedback tolerance.}{The hyperbola can offer excess protection at low targets and become infeasible at high ones. Pooling separates the two choices.}

\paragraph{Selecting the feedback bound.}
For $(p+qx)(1-x)$ the smallest nonnegative bound is $\max(0,q-p)$. Use the largest bound across plausible laws to compute the frontier. At $b=.12$ the $T=12$ rule forgoes $3.89$ points (Table~\ref{tab:funding}). At $b=.20$ it loses its class-wide guarantee but remains efficient under nominal depletion, where $b=0$ suffices. Historical input totals alone cannot identify how past settlement changes future opportunities.

\subsection{Refining the reward interval}\label{sec:refinement}
Keep the four-year horizon and set $m$ equal to the number of steps per month. Within each grid, match the first full reward and terminal volume of $\bar r_i=1/(1+i/(12m))$. Use $M_i(x)=(1-.95^{1/m})(1-x)$ to preserve monthly survival at full participation. The requirement corresponding to the continuous threshold is $b=1/(6m)$ per step. This comparison changes the resolution while holding the continuous bound fixed.

\begin{table}[!tbp]
\centering\renewcommand{\baselinestretch}{1}\small
\caption{Funding forgone by the sampled hyperbola, in percentage points of opening value. Each gap compares policies at the same final volume on that row. The scaled column multiplies the gap at $b=1/(6m)$ by $m$. The last column relaxes the requirement to zero. The limit row follows from integration in Supplement S1.}
\label{tab:refinement}
\begin{tabular*}{\linewidth}{@{\extracolsep{\fill}}rrrrr@{}}
\toprule
$m$ & $Y_h$ (\%) & At $1/(6m)$ & Scaled & $b=0$\\
\midrule
1 &63.1709&0.560427&0.560427&8.4829\\
12 &62.8902&0.060924&0.731083&9.8442\\
120 &62.8685&0.006229&0.747505&9.9628\\
480 &62.8667&0.001560&0.748893&9.9727\\
\midrule
$\infty$ &62.8661&0&0.749356&9.9760\\
\bottomrule
\end{tabular*}
\end{table}

At monthly resolution,~\eqref{eq:splitgap} assigns $0.547054$ points to feedback slack and $0.013373$ to curvature. Slack accounts for $97.6\%$ of the gap. As predicted, the scaled gap approaches a positive constant (Table~\ref{tab:refinement}). By contrast, if the designer requires only $b=0$, the optimizer can offer a constant tail reward. The gap then grows toward $9.976$ points. A finer grid cannot compensate for choosing a rule calibrated to a stronger guarantee than the designer requires.

\section{When the feedback bound is too low}\label{sec:gain}

The optimum in Section~\ref{sec:discrete} can trail the hyperbola. How much more can a rival collect if it must keep pace throughout? Proposition~\ref{th:discrete} prices a small lead. Larger leads can require costly increases in participation.

\subsection{An exact bound for a faster rival}
Fix $F$ and a nonincreasing reference $r\not\equiv0$ to ensure positive volume. For $\tau\ge0$ let
\begin{equation}\label{eq:advantage}
 R_b(\tau)=\sup_{M,\widetilde r}
 \left\{\frac{\widetilde D-D}{Y}-\tau W_1(\mu,\widetilde\mu)\right\},
\end{equation}
where both paths face the same admissible maps, $\widetilde X_i\ge X_i$ and $\widetilde X_n=X_n=Y>0$. A tie gives zero. The objective measures extra deposits per unit settled less $\tau$ per period of mean acceleration. Fixing $Y$ across environments preserves the supremum for small $Y$ but can lower it at larger volumes (Supplement S2.3, Lemma~S1).

The rival must match the full-payment prefix and the zero tail. Keep only the intervening dates $0<u_i<1$ and renumber them from $0$ to $m-1$. For $m\le1$ the gain is zero. Define
\[
 \psi^*(p)=\max_{0\le z\le1}\{pz-\psi(z)\},\qquad
 A_i(p)=\frac{\psi(u_i)-pu_i+\psi^*(p)}{u_i}.
\]
The loss $A_i$ vanishes only at $P_i$. The dual asks how little these marginal prices must change to satisfy the backward inequalities.

\begin{theorem}[Worst-case funding advantage]\label{th:dual}
For $m\ge2$ the exact value of~\eqref{eq:advantage} is
\begin{equation}\label{eq:dual}
\begin{aligned}
 R_b(\tau)&=\min_{p\in[0,\infty)^m}\ \max_{0\le i<m} A_i(p_i)\\
 \text{subject to}\quad
 p_{i-1}&\ge p_i+b\psi^*(p_i)-\tau,\quad 1\le i<m .
\end{aligned}
\end{equation}
In particular, $R_b(\tau)=0$ precisely when $\tau\ge c_b$.
\end{theorem}

\begin{proof}[Proof outline]
Normalize the interior reference flows and the rival's cumulative lead by the reference volume on these dates. Denote them by $a_i$ and $d_i$, with $\sum_i a_i=1$, $d_0=d_m=0$. The rival's flow and its upper bound on opportunities are
\[
 y_i=a_i+d_{i+1}-d_i,\qquad t_i=a_i/u_i+bd_i.
\]
At fixed positive flow, more opportunities reduce the required payment. Thus $t_i\psi(y_i/t_i)$ bounds that payment from below. To realize both paths with a common law, let $S$ be the interior volume. For $a_i>0$, set opportunity mass $Sa_i/u_i$ at the reference state and use slope $b$ up to the rival state, giving mass $St_i$. For sufficiently small fixed $Y$, both masses fit below the stock cap. Supplement S2 extends the maps, takes limits for boundary flows and dualizes flow conservation to obtain~\eqref{eq:dual}. Finally $A_i(P_i)=0$ and $\psi^*(P_i)=L_i$, recovering the slope test.
\end{proof}

\paragraph{Computing the bound.}
For tolerance $e\ge0$, each constraint $A_i(p_i)\le e$ defines a compact interval $[\ell_i,h_i]$ on the nonnegative axis. Start at $p_{m-1}=\ell_{m-1}$ and set
\[
 p_{i-1}=\max\{\ell_{i-1},p_i+b\psi^*(p_i)-\tau\}.
\]
Monotonicity gives the smallest feasible prices if no upper endpoint is exceeded. Any excess certifies infeasibility. Bisection on $[0,\max_i r_i]$ needs $O(m)$ interval evaluations per iteration. Prices above $P(1)$ are allowed since $\psi^*(p)=p-1$ there.

\begin{cor}[Local cost of crossing the threshold]\label{cor:quadratic}
Fix the grid, response and reference, with $m\ge2$. As $b$ decreases to $b_*=\min_{1\le i<m}(P_{i-1}-P_i)/L_i$ from above,
\[
 R_b(0)=\Theta(c_b^2)=\Theta((b-b_*)^2).
\]
\end{cor}
The smallest required change in marginal payments is linear in the violation, whereas $A_i$ grows quadratically near its minimum (Supplement S2). Thus a rule can lose its exact guarantee while leaving little room for a faster rival to improve funding. The constants depend on the grid and response.

\subsection{When the participation response differs}\label{sec:response}

Table~\ref{tab:gain} varies $\gamma$ in $F(r)=r^\gamma$ at $r_i=12/(12+i)$ and $b=1/6$. Corollary~\ref{cor:quadratic} varies $b$ at fixed $\gamma$, so its rate does not describe movement down this table.

\begin{table}[!tbp]
\centering\renewcommand{\baselinestretch}{1}\small
\caption{Monthly hyperbolic sharing. $c_b$ bounds extra funding per month of mean acceleration and $R_b(0)$ bounds total gain, both in basis points of settled value ($0.01\%$ each). The supremum may require a sequence of environments.}
\label{tab:gain}
\begin{tabular*}{\linewidth}{@{\extracolsep{\fill}}rrr@{}}
\toprule
Response $\gamma$ & $10^4 c_b$ per month & $10^4 R_b(0)$\\
\midrule
1.00&0&0\\
.99&0.272&0.000049\\
.98&1.843&0.041736\\
.95&10.809&1.963345\\
.90&37.323&14.437959\\
.80&121.788&75.005507\\
.50&670.853&529.248632\\
\bottomrule
\end{tabular*}
\end{table}

\insight{Failure of the test has a measurable cost.}{At $\gamma=.95$ a faster rule can deposit at most $1.97$ extra basis points of settled value. At $\gamma=.50$ the advantage can approach $5.29\%$.}

All seven bounds on $R_b(0)$ remain sharp when both schedules must settle exactly $10\%$ of the pool (Supplement S2.3, Lemma~S1).

\section{Implications for legacy Bitcoin claims}\label{sec:bitcoin}

\paragraph{Which claims enter the pool?}
Bitcoin Treasure Hunt concerns a designated residual pool, for example eligible P2PK outputs left after stronger recovery procedures. Suppose owners have a grace period to migrate to a protected destination without a special levy. If owners move value $S$ and other signers move $J$ during grace, the residual value is $U_0=V_0-S-J$ from an initial cohort $V_0$. Waiving the levy during grace does not guarantee that only prior owners settle.

After grace, $t$ counts blocks since a common deadline. The activation block pays in full. At every later height the claimant allowance, including any ordinary transaction fee, is $T/(T+t)$. A partial redemption leaves the residual claim on the original clock. The reserve receives value only on settlement. A competing signer, or \emph{finder} in the salvage analogy \citep{babbush}, faces exactly the same terms as a returning owner. At $3T$ the allowance equals PWLR's quarter ceiling. Before then the rule permits more, afterwards less.

\paragraph{Who keeps the reward?}
Suppose owners win at least a fraction $p$ of the value settled after grace. For a given history the smallest cumulative amount they could have won by date $i$ is $G_i^-=[X_i-(1-p)X_n]_+$. For divisible claims, assigning owners the last $pX_n$ realizes all these minima at once. Since rewards decline, moving any owner win earlier can only increase receipts. Their sharp gross receipt floor is therefore
\[
 A_{\min}(p)=\sum_{i=0}^{n-1}r_i(G^-_{i+1}-G^-_i).
\]
Without evidence for a positive $p$, the floor is zero. Even a guaranteed owner win at $4T$ returns only one fifth before ordinary fees. An early premium benefits only those owners who can claim in time.

\paragraph{What reaches miners?}
Let $D_i=(1-r_i)x_i$ enter the reserve after the payment $m_i=\eta_i B_i$ from its opening balance, with $B_0=0$, $0\le\eta_i\le1$ and $B_{i+1}=B_i-m_i+D_i$. Consider the constant reward $q=\sum_i r_i x_i/\sum_i x_i$ on the same nonzero history. It matches total deposits and collects at least as much by every date because each positive-volume prefix has mean reward at least $q$. It can therefore reproduce any feasible payment stream of the declining rule when release fractions are flexible (Supplement S2).

Applying both rules to 96 monthly P2PK input totals from 2018 through 2025 \citep{flows}, we obtain about 33,142 BTC in total deposits under each rule for $T=12$ months. At $\eta_i=1/12$, miners receive about 1,772 BTC under the hyperbola and 5,377 BTC under the fitted constant by month 24. The historical weights can count the same value repeatedly. This replay measures payout timing without estimating eligible supply or predicting behavior (Supplement S3).

\insight{The case for changing the split rests on behavior.}{On a fixed history, delaying collection adds no payout flexibility at the same total budget. A declining reward needs a reason on the claimant side, such as earlier participation or a deliberate preference for earlier claims.}

\section{Discussion}\label{sec:discussion}

The robustness threshold provides a way to choose $T$ when participation is approximately linear. If a designer requires tolerance to feedback up to a positive $\beta$ per unit time, then $T=2/\beta$ gives the slowest decline in the hyperbolic family that meets this continuous-time requirement. Alternatively, a community can first choose the time to equal division and inspect the implied guarantee. If the community also sets a volume target, the grid test in Section~\ref{sec:targets} determines whether the fitted rule still meets the required bound.

\paragraph{Paying for protection and simplicity.}
In Table~\ref{tab:funding}, increasing the required monthly bound from zero to $1/6$ reduces maximum deposits from $34.95\%$ to $27.03\%$ of opening value. Protection costs $7.92$ percentage points. Over the same range, the extra cost of using the hyperbola falls from $8.48$ to $0.56$ points. Retention rises because the stricter requirement lowers the benchmark while the hyperbola's deposits stay fixed. In the diffusion comparison, each of the three rules leads for some parameters (Supplement S3). All match final volume, but only the hyperbolic and exponential rules start at full payment. A designer confident that opportunities only deplete may prefer a constant reward after the opening period.

\paragraph{Scope of the guarantee.}
The necessity constructions exploit the full class of opportunity laws. Independent limits on contact rates or a fixed minimum volume can reduce the attainable advantage. In applications, estimating feedback requires separating the effect of past settlements from changes in the cost of claiming. Two histories with the same cumulative volume can also leave different populations outstanding.

For Bitcoin, even a positive share may be too small to cover fees. A wallet commits to amounts before confirmation, and a binding block limit can turn waiting into an additional deduction. A consensus proposal would need rules for delayed transactions, rounding, eligibility and activation. Our immediate-service model measures deposits. A finite reserve cannot fund a positive payment floor forever, and the additional security bought by any given payout depends on mining incentives \citep{ma2018,budish2025}.

\section{Conclusions}\label{sec:conclusion}
Give the claimant one share and add one share for the reserve per period. When participation is proportional to the reward share, the weakest interval is the one in which the reserve-to-claimant ratio grows most slowly. Raising that ratio at a constant rate gives the strongest guarantee in continuous time for a fixed final share and an immediate decline from full payment.

The same simplicity limits the designer's choices. Setting the time to equal division determines both the feedback the rule can tolerate and, in a given environment, how much value settles. At the matching threshold and volume, the funding gap to the best robust schedule vanishes as the time grid is refined. A community that sets its recovery target and required protection independently can instead use pooling to find the best feasible schedule and measure what simplicity would cost.

A designer can therefore compare policies without predicting participation exactly. The threshold tells the designer when earlier settlement must cost funding. Above it, the gain bound limits how much extra funding a faster rule could raise. Eligibility and payouts remain separate decisions.

\section*{CRediT authorship contribution statement}
\textbf{Hung-Nghiep Tran.} Conceptualization, Methodology, Formal analysis, Investigation, Software, Data curation, Validation, Visualization, Resources, Project administration, Supervision, Writing (original draft), Writing (review and editing).
\section*{Funding}
The author received no specific grant for this work.
\section*{Computational methods and data availability}
The \href{https://github.com/tranhungnghiep/robust-reward-scheduling}{replication package} includes code, tests, numerical results, and the 96 monthly observations used in the replay \citep{flows}. An optional script verifies the observations against the source. The author used ChatGPT and Codex (OpenAI, including GPT-6.3 Astra, GPT-6 Astra, and GPT-5.6 Sol) to help implement and test the optimization, simulation, and plotting code.
\section*{Declaration of generative AI use}
The author developed the original ideas and directed the research. OpenAI’s ChatGPT and Codex assisted with literature searches, mathematical derivations, numerical analysis, figure preparation, and drafting and editing the English text. The author reviewed and revised the work throughout its development and takes full responsibility for the article.
\raggedbottom
\ifdefined\reviewcopy\else\setlength{\bibsep}{1pt}\fi
\bibliographystyle{elsarticle-num-names}
\bibliography{sources}
\end{document}


\twocolumn[{\begin{minipage}{\textwidth}
{\small\color{sea}\sffamily SUPPLEMENTARY MATERIAL \quad / \quad DRAFT 24 \quad / \quad 21 DECEMBER 2026}\par\vspace{5pt}
{\fontsize{15}{18}\selectfont\bfseries\color{navy}Robust Reward Scheduling under Endogenous Participation:\par}
{\large Hyperbolic Sharing and an Application to Bitcoin\par}
\vspace{3pt}\textbf{Hung-Nghiep Tran}$^{1,2}$\quad{\small\texttt{nghiepth@uit.edu.vn}}\par
{\small $^1$University of Information Technology, Ho Chi Minh City, Vietnam\par
$^2$Vietnam National University, Ho Chi Minh City, Vietnam\par}
\vspace{6pt}
\textbf{Reading guide.} S1 gives the funding gap and sharp rates for a general response. S2 proves the grid test and the exact bound on a faster rival, including its local expansion. S3 specifies the experiments. S4 checks the pooling solution and convergence against independent calculations.
\vspace{7pt}\par\hrule\vspace{10pt}
\end{minipage}}]
\thispagestyle{plain}
\newcommand{\fundgap}{\mathcal G}
\newcommand{\diffop}{\mathrm d}
\newcommand{\ubarpart}{\bar u}
\newcommand{\rbarpart}{\bar r}
\newcommand{\wbar}{\bar w}
\newcommand{\xbarpart}{\bar X}
\section{Funding gaps for general responses}
We prove a generalization of Proposition 3, followed by the asymptotic expansion used in the article. Use the assumptions of Sections 3 to 5 of the article. In periods $i=0,\ldots,n-1$ write
\[
 X_0=0,\quad X_{i+1}=X_i+M_i(X_i)u_i,\quad
 x_i=X_{i+1}-X_i,\]
\[ D=\sum_i(1-r_i)x_i,\quad u_i=F(r_i).
\]
For $x<1$, $0<M_i(x)<1-x$. The transition is continuous and strictly increasing in the state. Assume $M_i(1)=0$ and $M_i(y)-M_i(x)\le b_i(y-x)$ for $y>x$. The constants $b_i$ may depend on the date. Let $\psi(u)=uF^{-1}(u)$ be strictly convex, $C^1$ on $[0,1]$, $C^2$ with positive second derivative on $(0,1]$. Define
\[
 P=\psi',\qquad L(u)=uP(u)-\psi(u),\]
\[ w=\Phi(u)=\int_u^1\frac{\psi''(v)}{L(v)}\,\diffop v,\]
\[ U=\Phi^{-1},\quad R(w)=F^{-1}(U(w)).
\]
A bar denotes the sampled rule $\wbar_0=0$, $\wbar_i-\wbar_{i-1}=\alpha_i>0$, $\ubarpart_i=U(\wbar_i)$, $\rbarpart_i=R(\wbar_i)$. Take $0\le b_i\le\alpha_i$ for $i\ge1$. On a uniform grid of step $h$ the matched case has $\alpha_i=b_i=\beta h$. For $F(r)=r$ and $\beta=2/T$ this gives $\rbarpart_i=T/(T+ih)$.

\textbf{Benchmark.} Let $Y=\xbarpart_n$. Maximize $D$ over nonincreasing robust schedules with $X_n=Y$ in the \emph{same nominal environment}. Either allow a free first payment ($j=0$) or fix $r_0=1$ ($j=1$). Write a star for this optimum and set $w_i^*=\Phi(u_i^*)$. The funding gap is $\fundgap=D^*-\bar D=Q_{\rm bar}-Q_*$, with $Q=\sum r_i x_i$. The continuous target need not equal $Y$. Each grid matches its own terminal volume.

\textbf{Date-specific requirements.} Proposition 2 gives $P_{i-1}\ge\min\{P(1),P_i+b_iL_i\}$. Its proof works index by index. In the necessity example one chooses the positive slope at the violating date and small constant rates with a decreasing tail at other dates. Theorem 3 uses only monotonicity of these backward maps, so its single-block construction also applies to date-specific bounds. With a fixed first payment apply that construction to the tail starting from the common state $X_1$. It gives the pointwise least cumulative path. Additional progress constraints that the sampled rule meets can only reduce its gap. The sharp lower rates below concern the comparison without extra checkpoints.

\subsection{A finite-grid bound without smooth dynamics}
Put $B=\wbar_{n-1}$, $u_B=U(B)$, $\ell(w)=L(U(w))$ and set
\[
 E=\sum_{i=j+1}^{n-1}\{\alpha_i-\log(1+b_i)\}.\]
\[ C_R=\max_{[0,B]}|R'|,\quad C_U=\max_{[0,B]}|(\log U)'|.
\]
\begin{theorem}[General funding gap] For $n\ge 2$, under either opening convention and any interim lower targets met by the sample, the gap satisfies
\[
 \boxed{\quad 0\le \fundgap\le Y E
 \left[C_R+C_U L(1)\left(\frac{1}{u_B}-1\right)\right].\quad} \tag{A}
\]
\end{theorem}
For matched steps, $E\le\frac12\sum_{i>j}b_i^2\le B\max_i b_i/2$, where the maximum is over $i\ge1$. For a linear response with matched uniform steps $b_i=2h/T$, writing $\lambda=h/T$ gives $\fundgap/Y\le (1+(n-1)\lambda)(n-1-j)\lambda^2$. This conservative bound establishes the rate. The expansion below gives its leading coefficient under smooth refinement.

\paragraph{Step 1. Recalibration.}
Differentiation gives $(P\circ U)'=-\ell$ and $(\log\ell)'=-U$. Hence
\[
 P(\ubarpart_{i-1})-P(\ubarpart_i)=\int_{\wbar_{i-1}}^{\wbar_i}\ell(s)\,\diffop s
 \ \ge\ \alpha_i\ell(\wbar_i).
\]
Thus the sampled rule is robust. On the optimal block, an unclipped step $d_i=w_i^*-w_{i-1}^*$ satisfies
\[
 b_i=\int_0^{d_i}\exp\!\left(\int_{w_i^*-v}^{w_i^*}U(s)\,\diffop s\right)\diffop v,
 \]
\[ \log(1+b_i)\le d_i\le b_i. \tag{B}
\]
Clipping at full payment still gives $d_i\le b_i$. If the free block starts at full payment it therefore weakly dominates the sampled rule in participation and strictly dominates somewhere, contradicting the matched target. Indeed, the integral in (B) is strictly larger than $d_i$ whenever $d_i>0$, and clipping makes it at most $b_i$. For $j=0$ strictness follows at step 1 from $d_1<\alpha_1$ if $w_0^*=0$. For $j=1$ it holds at $i=1$. No clipping occurs within the optimized block. Its rewards are positive since the required tail volume is positive and a zero terminal parameter would make the whole block zero.

The difference $e_i=w_i^*-\wbar_i$ is nonincreasing for $i\ge j$. It straddles zero by strict state comparison at the common terminal volume. Hence $0\le w_i^*\le B$ and $\max |e_i|\le E$. The common opening, if fixed, has zero error.

\paragraph{Step 2. Transfer to funding.}
Write $\Delta_i=\xbarpart_i-X_i^*\ge0$. The first optimized transition has $\Delta_j=0$. Using $1-u_i^*/\ubarpart_i\le C_U E$ gives
\[
 \Delta_{i+1}\le(1+b_i u_i^*)\Delta_i+C_U E\,\bar x_i .
\]
Since $\diffop L/\diffop P=u$, equality in the backward step implies $1+b_i u_i^*\le L(u_{i-1}^*)/L(u_i^*)$ for $i>j$. Iteration yields $\Delta_i\le C_U E Y L(1)/L(u_{i-1}^*)$ for $i>j$. Summation by parts gives
\[
 \fundgap=\sum_i(\rbarpart_i-r_i^*)\bar x_i+\sum_{i>j}(r_{i-1}^*-r_i^*)\Delta_i .
\]
The first term is at most $C_R E Y$. Using $(F^{-1})'(v)=L(v)/v^2$, the sum of reward differences divided by $L(u_{i-1}^*)$ is at most $\int_{u_B}^1 v^{-2}\diffop v$. This proves (A).

\subsection{The economic source of the gap}
Let $s_i$ denote the secant slope of $M_i$ between $X_i^*$ and $\xbarpart_i$, setting $s_i=b_i$ when $\Delta_i=0$. Define $B_\psi(v,u)=\psi(v)-\psi(u)-P(u)(v-u)$. The payment identity in Proposition 2 applied at the optimum gives the exact decomposition
\[
 \begin{aligned}\fundgap&=
 \underbrace{\sum_{i>j}(b_i-s_i)L(u_i^*)\Delta_i}_{\text{feedback slack times lead}}
\\ &\quad+\underbrace{\sum_{i\ge j}M_i(\xbarpart_i)B_\psi(\ubarpart_i,u_i^*)}_{\text{curvature cost}}.\end{aligned} \tag{C}
\]
Both terms are nonnegative. Equality in the backward step eliminates the remaining coefficient. This identity uses the terminal-only optimizer. For extra binding checkpoints there are additional terms. The curvature term is $O(Y E^2)$ at bounded $B$, since $\sum M_i(\xbarpart_i)\le Y/u_B$ and $\psi''$ is bounded on $[u_B,1]$.

\subsection{A sharp expansion under regular refinement}
\begin{theorem}[Terminal-only refinement]
Under either opening convention, impose only the terminal target after the opening. Take $nh=H$, $t_i=ih$, $b_i=\beta h$ with fixed $\beta>0$, and $\wbar_i=\beta t_i$. Assume $M_i/h=M(t_i,\cdot)+O(h)$ in $C^1$ uniformly in $i$, with $M$ twice continuously differentiable, $M_x\le\beta$, and the discrete assumptions on every grid. Assume $\psi$ is $C^3$ on $[U(\beta H),1]$. Let
\[
 u(t)=U(\beta t),\quad X'=m u,\quad X(0)=0,\]
\[ m=M(t,X(t))>0,
\; s=M_x(t,X(t)),\; k=-U'(\beta t)>0.
\]
Set $A(t)=\frac{\beta^2}2\int_0^t u(v)\diffop v$ and $W(t)=\exp(-\int_0^t s(v)u(v)\diffop v)$. Define
\[
 c=\frac{\int_0^H WmkA\,\diffop t}{\int_0^H Wmk\,\diffop t},\]
\[ Z(t)=W(t)^{-1}\int_0^t Wmk(c-A)\,\diffop v,
\]
where the last integrand is evaluated at $v$. Then
\[
 \boxed{\fundgap_h=h\int_0^H(\beta-s(t))L(u(t)) Z(t)\,\diffop t+O(h^2).} \tag{D}
\]
If $s<\beta$ anywhere on the path, $\fundgap_h=\Theta(h)$. If $s=\beta$ throughout the path, $\fundgap_h=\Theta(h^2)$.

\end{theorem}
\textbf{Proof.} Taylor expansion of (B) uniformly on $[0,B]$ yields $d_i=b_i-\frac12 b_i^2 U(w_i^*)+O(h^3)$. Step 1 gives $e_i=O(h)$. Summing, $e_i=h[c_h-A(t_i)]+O(h^2)$ for $i\ge j$, with bounded $c_h=e_j/h$ since $A(t_j)=O(h)$. Thus $\ubarpart_i-u_i^*=h k(t_i)[c_h-A(t_i)]+O(h^2)$. Each state approximates $X(t_i)$ to $O(h)$ by the Euler estimate. The recursion for $\Delta_i/h$ is Euler's method for $Z'=suZ+mk(c_h-A)$, up to a uniform one-step error $O(h^2)$, starting at zero at $t_j$. For $j=1$ both policies pay in full at zero, so $\Delta_1=0$ exactly. Since $Z(h)=O(h)$, starting the scaled recursion there adds only $O(h)$ to its error. Thus the terminal condition implies $c_h=c+O(h)$ as $\int_0^H Wmk\,\diffop t>0$, and $\Delta_i=hZ(t_i)+O(h^2)$.

The integrand defining $WZ$ changes sign once, from positive to negative, and has zero integral. Hence $Z>0$ in the interior. At nonzero leads, the uniform derivative estimate gives $s_i=h s(t_i)+O(h^2)$. At zero leads the choice of secant is immaterial. Hence the first sum in (C) is the Riemann sum in (D) up to $O(h^2)$, and the second sum is $O(h^2)$. If $s<\beta$ somewhere, continuity gives a positive coefficient. If $s=\beta$ throughout, the curvature term divided by $h^2$ tends to $\frac12\int_0^H m\psi''(u) k^2(c-A)^2\diffop t>0$. This proves the second-order lower bound as well.

\subsection{Coefficients and a persistent gap}
\paragraph{The four-year experiment.}
Use time units of $T=12$ months, $H=4$, $\beta=2$, $h=1/(12m)$ for $m$ steps per month. Take $F(r)=r$, $a=-12\log(.95)$ and $M_i(x)=(1-e^{-ah})(1-x)$. The first payment is full. The limiting state is $X=1-z^{-a}$ with $z=1+t$. Direct integration gives
\[
 Z(t)=a z^{-a-1}\!\left(\log z-\frac{z-1}{4}\log5\right),
\]
\[ C=a(2+a)\int_1^5 z^{-a-3}\!\left(\log z-\frac{z-1}{4}\log5\right)\diffop z .
\]
Thus $C=0.08992271378$ in $\fundgap_h=Ch+O(h^2)$. In percentage points of opening value the leading prediction is $0.74935595/m$. This is a limit calculation, independent of the discrete solver.

\paragraph{Two additional checks.}
For $M(t,x)=.1$ over the visited states, (D) gives $C=.1[(1-5^{-2})/2-\log(5)/5]=.01581124$. At $m=480$ the computed $\fundgap_h/h$ is $.01580331$. For the binding model $M(t,x)=1/24+2x$, the limiting terminal volume is $1/2$. Here $\fundgap_h/h^2$ is $.006336$ at $m=120$ and $.006347$ at $m=480$. Both laws can be multiplied beyond $x=.6$ by $1-[(x-.6)/.4]^3$ to vanish at one with the required slope and smoothness. The discrete maps $hM$ obey the assumptions for sufficiently small $h$. For the coarsest binding grid $m=1$ use $\min\{h(1/24+2x),.8(1-x)\}$ instead. The cap lies beyond all matched states. Continuing the affine law when bracketing the root gives the same comparisons because any trajectory above $.6$ has already exceeded the target.

\paragraph{Why matching the bound matters.}
Keep the four-year hyperbola while requiring only $b_i=0$. After the first full period, the optimum is constant. Matching volume implies a limiting share $\log(5)/4$. The initial period has vanishing weight, so
\[
 \lim_{h\downarrow0}\fundgap_h
 =\frac{a}{1+a}(1-5^{-1-a})-(1-5^{-a})\frac{\log5}{4}
 =.09975996 .
\]
The gap remains almost ten percentage points. More generally (A) controls a smaller required bound if the accumulated mismatch $\sum_{i>j}(\alpha_i-b_i)$ vanishes. A stronger requirement can make the sampled rule infeasible. Rounding, queues and calendar-dependent responses need separate analysis.

\subsection{A second-order correction for a linear response}
\textbf{Purpose.} This check shows where the first-order loss comes from. It changes the sharing convention. The original hyperbola remains the simple equal-increment rule.

Write $\lambda=h/T$, $b=2\lambda$ and $y=1/r$. Hold the first reward at one. For $i\ge1$ define
\[
 z_i=1+c+i\lambda,\qquad
 \widehat y_i=z_i-\lambda\log\frac{z_i+2\lambda}{1+c+2\lambda},
 \]
\[ \widehat r_i=1/\widehat y_i .
\]
Choose $c\ge0$ to match exactly the terminal volume of the sampled hyperbola, with no extra checkpoints. At $c=0$ each tail reward exceeds the sampled reward, and the rewards decrease continuously and strictly to zero as $c$ increases. Strict state comparison gives a unique $c$.

\paragraph{Feasibility and error.}
For a strictly declining tail below full payment, the discrete robust condition after the first period is $y_i-y_{i-1}\ge g(y_i)$, $g(y)=\lambda y/(y+\lambda)$. The initial step from full payment is exempt. For $i\ge2$ the residual is
\[
 \begin{aligned}\rho_i&=\widehat y_i-\widehat y_{i-1}-g(\widehat y_i)\\
 &=\frac{\lambda^2}{\widehat y_i+\lambda}
 -\lambda\log\left(1+\frac{\lambda}{z_i+\lambda}\right).\end{aligned}
\]
Because $x/(1+x)\le\log(1+x)\le x$, this lies between zero and
\[
 \frac{\lambda^2(z_i-\widehat y_i+\lambda)}
 {(\widehat y_i+\lambda)(z_i+2\lambda)}
 \ \le\ \lambda^3[1+\log(1+H/T)] .
\]
The same positive increment formula, applied with a virtual $\widehat y_0=1+c$, gives $\widehat y_1>1$. Calibration forces $c\le\lambda\log(1+H/T)$ since otherwise all rewards would be below the sampled rule.

The terminal-only optimum with common full first reward satisfies $y_i^*-y_{i-1}^*=g(y_i^*)$ for $i\ge2$. Set $d_i=\widehat y_i-y_i^*$. The mean-value theorem gives
\[
 d_{i-1}=(1-\theta_i)d_i-\rho_i,\qquad
 0\le \theta_i\le\lambda^2/(1+\lambda)^2.
\]
Matched settlement forces both signs or equality throughout the tail. Iterating forward from a nonpositive value for the positive part, and backward from a nonnegative value for the negative part, bounds $\max|d_i|$ by $\sum_i\rho_i\prod_i(1-\theta_i)^{-1}=O(\lambda^2)$ at fixed $H/T$. Both paths stay in a fixed positive reward interval at fixed $H/T$. Applying Step 2 to the corrected robust schedule with clock error $2\max|d_i|$ gives $0\le D^*-\widehat D=O(Y\lambda^2)$ uniformly over admissible dynamics. The result requires matching the target again.

\paragraph{Numerical effect.}
In the monthly experiment, the gap falls from $0.56043$ to $0.02211$ percentage points. At 12 steps per month it falls from $0.06092$ to $0.000238$. The adjustment depends on a fitted intercept and a logarithm. Its main value here is to isolate the price of keeping equal increments. A continuous feedback certificate for the original rule should not be assigned to this modified discrete rule.

\section{Additional proofs and implementation details}

\subsection{Necessity in Proposition 2}
Suppose $P_{i-1}-P_i<bL_i$ with $u_{i-1}<1$. Necessarily $0<u_i\le u_{i-1}<1$. Set
\[
 M(x)=\min\{a+bx,(1-x)/2\}
\]
at all dates. Both branches preserve strict state order under the transition and satisfy the upper slope bound. For sufficiently small $a>0$, $X_k\le a\sum_{j<k}(1+b)^j$ keeps the whole reference on the affine branch. Raise just $X_i$ by $\epsilon>0$, recomputing the two affected controls as flow divided by opportunity mass. Both remain interior and change by $O(\epsilon)$. Their tangent remainders are $o(\epsilon)$. The payment identity in Proposition 2 gives
\[
 \widetilde Q-Q=(P_{i-1}-P_i-bL_i)\epsilon+o(\epsilon)<0
\]
for sufficiently small $\epsilon$. Funding rises at the same terminal volume.

\subsection{Continuous acceleration and the sharp slope}

Let $\mu(dt)=dX(t)/Y$ and $\widetilde\mu(dt)=d\widetilde X(t)/Y$ with $Y=X(H)=\widetilde X(H)>0$. For $\Delta=\widetilde X-X\ge0$, the one-dimensional transport formula \citep{vallender} gives
$YW_1=\int_0^H\Delta(t)\,dt$.
Under the assumptions of Theorem 1, the least nonnegative bound on $(\widetilde D-D)/(YW_1)$ over strict accelerations is
\[
 c_\beta=\left[\operatorname*{ess\,sup}_{u<1}
 (\dot P+\beta L)\right]_+,
\]
with zero for an empty set. The upper bound follows by discarding the nonnegative curvature cost in the payment identity. For $0<a<c_\beta$, the set on which $u<1$ and $\dot P+\beta L>a$ has positive measure. Remove the finitely many breakpoints. Continuity on each smooth piece gives a closed interior interval of positive length on which both strict inequalities persist. In the affine construction of Theorem 1 choose a smooth nonzero $h\ge0$ supported there. The ratio for $\Delta=\epsilon h$ tends to $\int(\dot P+\beta L)h/\int h>a$ as $\epsilon\downarrow0$. Letting $a$ approach $c_\beta$ proves sharpness.

\subsection{Exact flow reduction for Theorem 4}

Fix a nonzero, nonincreasing reference. Each comparison uses common admissible maps $M_i$ and a common $Y>0$. A rival with a weak lead must match the full-payment prefix by induction from the common initial state. Since flows are nonnegative and final volumes agree, it must also match the zero tail. With at most one remaining date the entire path coincides. Otherwise use the $m\ge2$ interior dates numbered as in Theorem 4.

Define $C(y,t)=t\psi(y/t)$ for $0\le y\le t$, $t>0$, with $C(0,0)=0$ and $+\infty$ elsewhere. This closed convex perspective \citep[Sec.~3.2.6]{boyddual} is continuous on its feasible cone, including the origin since $0\le C\le t$. For fixed $y$ its derivative in $t$ is $-L(y/t)\le0$ in the interior.

\begin{lemma}[Realizability at fixed volume]\label{lem:real}
Let $a$ range over the probability simplex, $d_i\ge0$ with $d_0=d_m=0$, $y_i=a_i+d_{i+1}-d_i$, and $t_i=a_i/u_i+bd_i$. Then
\begin{equation}\label{eq:flows}
R_b(\tau)=\max_{a,d}\left\{
\sum_{i=0}^{m-1}\big[r_i a_i-C(y_i,t_i)\big]
-\tau\sum_{i=1}^{m-1}d_i\right\}.
\end{equation}
The same supremum holds at any prescribed volume
\[
 0<Y<\frac{1}{1+1/u_{\min}+b},\qquad
 u_{\min}=\min_{0\le i<m}u_i .
\]
\end{lemma}
\begin{proof}
Let $S$ be the total reference flow over the interior dates. Set $a_i=x_i/S$ and $d_i=\Delta_i/S$. Conservation gives $y_i=\widetilde x_i/S$. The slope bound gives $M_i(\widetilde X_i)/S\le t_i$. Thus $C(y_i,t_i)$ is a lower bound on the rival payment divided by $S$. The original penalized gain is at most $S/Y$ times the objective at this point. Since $S/Y\le1$ and $d=0$ yields zero, the maximum bounds all comparisons. It exists since $y_i\ge0$, $\sum_i y_i=1$ and $d_i=\sum_{j<i}(y_j-a_j)\le1$ give a compact feasible set.

For the reverse bound, fix any such $Y$ and a feasible point with all $a_i>0$. Choose $\kappa<1$ so that
\[
 Y(1/u_{\min}+b)<\kappa(1-Y).
\]
If the prefix has $k>0$ dates, assign it total volume $0<e<Y$ using $M(x)=\min\{e/k,\kappa(1-x)\}$ at each date. Otherwise set $e=0$. Put $S=Y-e$. Prescribe interior flows $Sa_i$ and $Sy_i$. Both paths stay at or below $Y$ since each flow vector is nonnegative and sums to $S$. Given the reference state $X_i$ before period $i$, define
\[
 M_i(x)=\min\{Sa_i/u_i+b(x-X_i)_+,\ \kappa(1-x)\}.
\]
Use $\kappa(1-x)$ with zero controls on the tail. All maps are positive below one, obey the stock cap and have secant slopes in $[-\kappa,b]$. Thus each transition has secant slopes at least $1-\kappa>0$.

The cap is slack on the prefix and interior dates along both paths. Indeed $e/k<Y<\kappa(1-Y)$ when $k>0$ and $St_i\le Y(1/u_{\min}+b)$ since $d_i\le1$. At $X_i$ and $X_i+Sd_i$ the opportunity masses are therefore $Sa_i/u_i$ and $St_i$. Controls $u_i$ and $y_i/t_i$ realize the flows by induction. The normalized gain including the timing charge equals $S/Y$ times the objective in~\eqref{eq:flows}. Letting $e$ tend to zero when $k>0$ removes this factor while keeping $Y$ fixed.

For zero coordinates in $a$, first mix the point with a strictly positive simplex vector and zero lead. The flow constraints are affine and the perspective is continuous on the feasible cone. Taking the mixing weight to zero proves the reverse bound.
\end{proof}

\paragraph{Why volume matters.}
With a nonempty full-payment prefix, every comparison has $S/Y<1$, so no pair attains a positive $R_b(\tau)$. A tie attains zero. The volume condition is sufficient. At larger volumes the stock cap can lower the supremum. For two dates, $F(r)=r$, $r_0=r_1=1/2$ and $b=1$, take $a_0=a_1=1/2$ and $d_1=.04$. Equation~\eqref{eq:flows} gives a gain of at least $.5-.54^2-.46^2/1.04>.0049$ at $\tau=0$. In contrast, at fixed $Y$ the reference satisfies $X_1>2Y-1$ by the stock cap. The rival's total opportunity mass is below $2-\widetilde X_1\le2-X_1<3-2Y$. Cauchy--Schwarz bounds its payment below by $Y^2/(3-2Y)$. At $Y=.7499$ the gain per unit is therefore below $.5-Y/(3-2Y)<.000134$.

\subsection{Duality and local sensitivity}

\paragraph{Duality.}
In~\eqref{eq:flows} treat $y_i$ as a separate variable and add $p_i(y_i-a_i-d_{i+1}+d_i)$ to the objective. Maximizing in $y_i$ gives $t_i\psi^*(p_i)$ including at $t_i=0$. The coefficient of each internal $d_i$ is $p_i-p_{i-1}+b\psi^*(p_i)-\tau$, which must be nonpositive for the supremum to be finite. The remaining supremum over $a$ equals $\max_i A_i(p_i)$. Take $a_i=1/m$ and all internal $d_i=\epsilon>0$. At zero lead $0<a_i<a_i/u_i$, so for sufficiently small $\epsilon$ the affine conservation equations give $0<y_i<t_i$ simultaneously. Relative-interior Slater duality \citep[Sec.~5.2.3]{boyddual} applies. Replacing each negative price by zero preserves feasibility and weakly improves the objective since $\psi^*(p)=0$ for $p\le0$ and $\tau\ge0$. At $p\ge P(1)$, $A_i(p)=(1/u_i-1)p+O(1)$ with positive slope. Thus finite sublevels are compact and the minimum is attained. Equality in the conjugate inequality requires $p_i=P_i$ since $0<u_i<1$. This proves Theorem 4.

\paragraph{Proof of Corollary 1.}
Write $H_b(p)=p+b\psi^*(p)$. Since the maximizer in $\psi^*$ lies in $[0,1]$, $H_b$ is $(1+b)$-Lipschitz. Set $p_{m-1}=P_{m-1}$ and $p_{i-1}=\max\{P_{i-1},H_b(p_i)\}$. Then
\[
 0\le p_{i-1}-P_{i-1}\le c_b+(1+b)(p_i-P_i).
\]
For fixed $m$ and bounded $b$ the maximum error is $O(c_b)$. Conversely at a most violated constraint every feasible vector satisfies $c_b\le(2+b)\|p-P\|_\infty$. Local inversion of $P$ at each interior control gives
\[
 A_i(P_i+e)=\frac{e^2}{2u_i\psi''(u_i)}+o(e^2).
\]
The constructed vector gives an upper bound of order $c_b^2$. Compact sublevels and the unique zeros of $A_i$ then force every optimum into the Taylor neighborhoods as $b\downarrow b_*$. The lower error bound gives the matching order. Since the finite set of binding indices has positive $L_i$, $c_b=\Theta(b-b_*)$.

\paragraph{One binding date.}
If only index $k$ binds at $b_*$, let $w_i=\sqrt{2u_i\psi''(u_i)}$. Then
\[
 R_b(0)=\frac{c_b^2}{[w_{k-1}+(1+b_*u_k)w_k]^2}+o(c_b^2).
\]
Indeed at tolerance $e\downarrow0$ the interval endpoints are $P_i\pm w_i\sqrt e+o(\sqrt e)$. Other constraints have strict slack. The first feasible tolerance therefore has the upper endpoint at $k-1$ equal to $H_b$ of the lower endpoint at $k$. Expand using $H'_{b_*}(P_k)=1+b_*u_k$. This gives the displayed coefficient. The result holds locally for a fixed schedule and response, independently of the grid refinement studied in S1.

\paragraph{Changing the timing criterion.}
For nonincreasing policies, $c_b\le\tau$ replaces $G(v)$ by $P^{-1}(\min\{P(1),P(v)+[bL(v)-\tau]_+\})$. The map is nondecreasing. The least-path proof of Theorem 3 still applies and the strict curvature remainder gives optimality for $D-\tau\sum_{i=1}^{n-1}X_i$. For $\tau>0$ this changes the objective. All funding frontiers in the article use $\tau=0$.

\subsection{Checks for the acceleration experiment}

\paragraph{Response sensitivity.}
The program \texttt{gain.py} takes $r_i=12/(12+i)$, $b=1/6$ and $\tau=0$. Drop period zero, where $u_0=1$. For $F(r)=r^\gamma$ and $C=1+1/\gamma$ we have $P_i=Cr_i$ and, for nonnegative prices,
\[
 \psi^*(p)=
 \begin{cases}
 (p/C)^{\gamma+1}/\gamma,&0\le p\le C,\\
 p-1,&p>C .
 \end{cases}
\]
The indicator of a positive gain is $\max_{i\ge2}\{b r_i^{\gamma+1}-(\gamma+1)(r_{i-1}-r_i)\}>0$. The table varies the response while holding the reward rule fixed.

\paragraph{Checking both sides.}
After 60 outer bisections in $\sqrt e$, the backward test identifies an interval $i,\ldots,j$ where the lower endpoint at $j$ forces the upper endpoint at $i$. At 55 decimal digits, solve $A_i(H_b^{j-i}(p))=A_j(p)$ for $p\le P_j$ on the branch with $H_b^{j-i}(p)\ge P_i$, where the superscript denotes composition. Use the resulting loss as a trial tolerance and check all dates again. The six positive cases in increasing order of $\gamma$ use $(2,47),(1,47),(1,47),(4,47),(18,47),(39,47)$ on the original calendar.

On the binding interval choose rival controls maximizing $p_k z-\psi(z)$, with $p_j=p$ and $p_{k-1}=H_b(p_k)$. Elsewhere match the reference. Set reference opportunities to $10^{-4}$ at $i$ and $10^{-32}$ at other dates except $j$. At $j$ set the mass to $(1+b\widetilde u_j)\Delta_j/(u_j-\widetilde u_j)$ to close the lead. For all seven rows of Table~5, $u_{\min}\ge12/59$, so Lemma~\ref{lem:real} applies for $0<Y<12/73$. Rescale the intercepts to give $Y=.10$ and use $\kappa=.6$. The code checks the cap, path order and terminal volumes. The gap between each computed dual value and the normalized gain is below $10^{-27}$. These are high-precision numerical checks without interval arithmetic.

\paragraph{Independent optimization.}
With NumPy seed 7210, draw 60 grids of 2 to 9 dates. Sort independent uniform rewards on $[.1,.99]$ in descending order. Draw $\gamma$ on $[.5,2]$ and $b$ on $[.01,1.5]$ uniformly. With equal probabilities set $\tau=0$ or draw it uniformly on $[0,.16]$. SLSQP solves~\eqref{eq:flows} directly with $a_i\ge10^{-8}$ for numerical stability, starting at equal flows and zero lead. All solves reported success and agreed with the dual within $10^{-6}$. The tests include the two-date case $r_i=1/2$, $b=\gamma=1$, $\tau=0$, where balancing the two losses gives $(5-2\sqrt6)^2/2$.

\paragraph{Local coefficient.}
For $\gamma=1$, only the last date binds at $b_*=59/348$. With $\delta=b-b_*>0$, the predicted limit of $R_b(0)/\delta^2$ is $0.0005039212363$. At $\delta=10^{-4}$ the ratio is $0.00115622$. At $10^{-6}$ and $10^{-10}$ it is $0.0005039211364$ and $0.0005039212363$. The code checks the entire chain at 65 decimal digits with interval endpoints $2u_i\pm2\sqrt{u_i e}$ in this regime. The approximation is local.

\paragraph{Crossing paths.}
For the monthly depletion example use $r_0=1$ and compute backward for $i=46,\ldots,1$ by
\[
 r_i=r_{i+1}+r_{i+1}^2/12+.025\,\mathbf 1_{\{i=40\}}.
\]
Fit $r_{47}\simeq .187666389$ to the hyperbola's final volume. Both rules satisfy Proposition 2 at $b=1/6$. The alternative settles $35.2585\%$ and $49.7727\%$ by months 12 and 24, compared with $35.3929\%$ and $49.6899\%$ for the hyperbola. A shorter mean time can therefore accompany slower early progress.

\subsection{Direct comparison for Algorithm 1}
From each binding mark $a$, take the largest required level $v_{aj}$ over later marks and continue to the last maximizer $j$. On feasible instances this level is finite, meets all intervening marks and reaches $Y_j$ exactly. Propagating that same profile from $Y_j$ still meets all subsequent marks. Hence successive chosen levels cannot increase. The crossing argument in Theorem 3 establishes path minimality. At most $K+(K-1)+\cdots+1$ scalar solves are needed. Both implementations use the same profile model. S4 gives a separate optimization in the rewards.

\paragraph{A limitation of additive coordinates.}
For $M(x)=(p+qx)(1-x)$, write $T_v(x)=x+vM(x)$. Direct expansion gives
\[
T_v(T_u(x))-T_u(T_v(x))=quv(v-u)M(x)^2.
\]
For $q>0$ and distinct positive controls these transitions fail to commute in the interior. Thus no common injective change of state converts every transition to a translation $z(T_u(x))=z(x)+g(u)$. Pooling relies only on order preservation here.

\subsection{Timing of payments on a fixed history}
Fix flows $x_i$, declining shares $r_i$ and their value-weighted average $q$. Write $B_i$ for opening balance, $D_i$ for deposits, $\eta_i$ for the release fraction and $m_i$ for the payment out of that balance.
\begin{proof}
The weighted mean claimant share in any positive-volume prefix is at least $q$. Thus the cumulative deposit advantage of the constant rule is $\sum_{i<k}x_i(r_i-q)\ge0$. For a constant release fraction $\eta$, cumulative credits through period $k-1$ are
\[
 \sum_{j=0}^{k-1}m_j=\sum_{i=0}^{k-2}[1-(1-\eta)^{k-1-i}]D_i.
\]
These weights decrease with $i$ and the current deposit is unavailable. Summation by parts preserves the ordering.

With flexible release, a nonnegative payment stream is feasible exactly when
\begin{equation}\label{eq:cash}
 \sum_{i=0}^k m_i\ \le\ \sum_{i<k} D_i\qquad\text{for every }k.
\end{equation}
The right side excludes the current deposit. The inequalities ensure $m_k\le B_k$, so choose $\eta_k=m_k/B_k$ when $B_k>0$ and zero otherwise. The prefix advantage transfers all these inequalities to the constant rule.
\end{proof}

\section{Reproducing the feedback and funding comparisons}\label{sec:rep}
This section specifies the experiments with uncertain feedback in the main paper. All model amounts are fractions of initial face value. The code multiplies by 100 for percentage plots. The entries in the historical CSV files use BTC.

\subsection{Testing the threshold}

Take $F(r)=r$, $H=48$ months and $r_H(t)=12/(12+t)$. Its radius is $1/6$ per month. Write $A(t)=12\log(1+t/12)$ for integrated participation. In the affine environment of Theorem 1, set $Y=.5$ and vary the slope $\beta$, recalibrating its intercept each time. Generate a rival by differentiating
\[
 \widetilde A(t)=A(t)+\epsilon\sin^2(\pi t/H).
\]
For $\epsilon=.15$ months, the perturbation to the reward slope is bounded by $2\epsilon\pi^2/H^2<12/(12+H)^2$. Thus both schedules decrease, start and finish at identical shares, and settle half the pool. The rival leads at every interior time. Integrating the flows independently as an initial value problem reproduces the analytic state and quadrature results within $10^{-10}$.

At the threshold, the hyperbola collects $33.3333\%$ and the rival $33.3251\%$. With slope $.20$, the rival leads by $0.46$ percentage points at month 24 and collects $34.3605\%$ against $34.3289\%$. The benefit can be small. At $.17$ this particular advance still loses funding, but reducing $\epsilon$ to $.0001$ months reverses the sign. The payment decomposition in Theorem 1 explains this reversal. A first-order gain can be outweighed by the second-order payment cost of a larger advance.

\subsection{Continuous calculation}
For $T=12$, $H=48$ and $Y=.5$, put $A_0=T\log(1+H/T)$. For every slope $\beta\in\{.08,.12,1/6,.17,.20,.30\}$ set $a=\beta Y/(\exp(\beta A_0)-1)$. For $e\in\{0,.0001,.15\}$ use
\[
 A_e(t)=T\log(1+t/T)+e\sin^2(\pi t/H).
\]
Compute $X(t)=a(\exp(\beta A_e(t))-1)/\beta$ and integrate $(1-\dot A_e)\dot A_e(a+\beta X)$ by quadrature. Independently integrate the coupled state and deposit equations using adaptive Runge--Kutta integration with relative tolerance $2\times10^{-13}$ and absolute tolerance $2\times10^{-15}$. Compare the states at months 24 and 48 and total deposits. See \texttt{radius\_witness.csv}.

For the nominal frontier set $a=(\log 2)/A_0$ and $M=a(1-X)$. We write $d=1+c/2$ in the linear-response form of the continuous optimum, so $r=1/\max(1,d+\beta t/2)$. For $\beta>0$, let $s$ be $2(1-d)/\beta$ truncated to $[0,t]$. The integral equals $t$ if $s=t$. Otherwise
\[
 \int_0^t r(v)\,dv=s+\frac2\beta\log\frac{d+\beta t/2}{d+\beta s/2}.
\]
Set the integral at $H$ to $A_0$ and solve for $d$ by Brent's method. For zero feedback use the constant $A_0/H$. The nominal state is one minus the exponential of $-a$ times this integral. Integrate deposits on either side of the full-payment cutoff. See \texttt{radius\_frontier.csv}. The grid calculation in \texttt{radius\_grid.csv} uses the stable update $r_i=2r_{i-1}/(1+\sqrt{1+4hr_{i-1}/T})$. At a step of one month the maximum absolute reward discrepancy over four years is $.01451$. At $1/4320$ month it is below $3.6\times10^{-6}$. These comparisons keep the initial share and the slope parameter fixed.

\subsection{Block pooling with a positive bound}
The implementation in \texttt{robust\_pool.py} parametrizes a profile by its terminal reward. The participation parameter in the theorem is this reward raised to $\gamma$. For each block, propagate the state from its left target. Solve for the terminal parameter of the profile by Brent's method, checking whether the full profile can meet the right target. For a flat root interval at full payment the code bisects for the smallest saturating parameter. It treats shortfalls below $2\times10^{-14}$ at full payment as numerical error. Both the stack and the all-endpoints method use this block solver. In the latter, from a binding date take the largest required level across all later marks, use the profile up to the last maximizer and repeat. We report the number of block solves, excluding internal root iterations.

\paragraph{Checks against the direct scan.}
Of the 2,400 random instances, 1,863 contained a locally infeasible interval and 962 reached full initial payment. Some instances required $2K-1$ stack solves. We found no violation of path minimality or funding optimality above $10^{-10}$ in 2,136 feasible random comparisons and 780 grid comparisons. The annual example uses \texttt{pooling\_figure.py}. It exports the local levels, pooled levels and path comparisons in \texttt{pooling\_example.csv}.

\paragraph{Random paths.}
With Python random seed 334521, sample $n$ uniformly from 3 through 16, $\gamma$ uniformly from $\{.5,1,2\}$ and $b$ from the list $(0,0,.05,.2,.5,.85)$. Independently draw $p_i$ uniformly on $[.005,.45]$ and $q_i$ conditionally uniformly on $[0,\min(.88-p_i,b+p_i)]$. Then $M_i=(p_i+q_iX)(1-X)$ obeys the slope bound and strict state order. Include each interim check with probability $.7$. At each selected date including the horizon, multiply full-reward progress by a uniform $[0,1]$ variate with probability $.75$. Otherwise multiply by $.85$, replaced by one on every fifth instance starting with the first. Take the running maximum. This produces lower bounds and a feasible terminal target.

Independently generate three sets of decreasing profile parameters per instance by sorting uniform variates and multiplying by a common scale, clipping at one. Each date uses that date's value of its selected profile. Solve for the scale matching terminal volume. Keep only competitors meeting the progress targets within $10^{-10}$. These challengers need not be optimal. The tests compare paths, payments, profile inequalities and the direct solution.

\paragraph{Small grid.}
For $n=4,5$, $b=0,.2,.6$ and $\gamma=.5,1,2$, use $p_i=.10+.02(i\bmod3)$ and $q_i=.095+b(i\bmod3)/2$. Enumerate nonincreasing rewards on $\{.2,.4,.6,.8,1\}$ satisfying the discrete robustness condition. For each sequence, retain its exact terminal amount and require 89\% of its progress at dates $1,\lfloor n/2\rfloor,n-1$. The optimum is free to use intermediate reward values. The files \texttt{robust\_pool\_checks.csv} and \texttt{robust\_pool\_frontier.csv} give verification summaries and the monthly funding calculations.

\subsection{Repeated offers}
Suppose in each period a remaining unit has an opportunity with probability $a_i\in(0,1)$, independent of cost. On first contact a candidate draws a fixed cost. On each subsequent contact a new independent candidate appears with probability $\rho$, otherwise the previously unsuccessful candidate returns. With a declining reward, a rejected offer cannot become profitable for the same candidate. A profitable opportunity is accepted at once if waiting cannot lower the cost, increase the reward or confer another advantage. Break indifference in favor of acting. The mass never contacted before $i$ is $h_i=\prod_{j<i}(1-a_j)$. Consequently,
\begin{equation}\label{eq:persistent}
 M_i(X)=a_i\{h_i+\rho(1-X-h_i)\}.
\end{equation}
This ranges from a single persistent candidate ($\rho=0$) to fresh draws ($\rho=1$). On reachable states $X\le1-h_i$, the slope is $-a_i\rho$. Extend the law by $a_i(1-X)$ above that interval. This behavioral derivation applies to nonincreasing offers. A rising offer could reactivate past candidates. For a theorem allowing arbitrary competitors, the reduced-form opportunity law remains fixed across competitors. Its behavioral interpretation under persistent costs therefore supports the comparison within declining schedules only.

\subsection{Three-rule comparison}
For $M=(p+qX)(1-X)$ and $F(r)=r^\gamma$ in discrete time the counting grid uses
\begin{align*}
p&\in\{.0001,.0005,.001,.002,.005,.01,.02,.05\},\\
q&\in\{0,.025,.05,.075,.10,.125,.15,.175,\\
 &\hspace{2em}.20,.25,.30,.35,.40,.45,.50\},\\
\gamma&\in\{.5,1,2\},\qquad Y\in\{.25,.50,.75\}.
\end{align*}
Use $i=0,\ldots,47$. With $v$ the reward at $i=1$, the three schedules are $v$, $v/[v+i(1-v)]$ and $v^i$, with both declining rules starting at one. The limit at $v=0$ for either declining rule consists of one full payment followed by zeros. All targets exceed the first period's maximum. Exclude targets above full-reward settlement. Fit each remaining target by bisection in $v$. The largest absolute terminal discrepancy is below $10^{-12}$. We declare a tie if the two largest deposits differ by at most $10^{-12}$ of opening value. No counting-grid comparison ties.

For $\gamma=.5,1,2$ in order, the counts of constant, hyperbolic and exponential wins are $(146,86,56)$, $(142,82,64)$ and $(132,84,72)$. The complete table is \texttt{feedback\_grid.csv}. For the separate replacement experiment with $\rho=0,.5,1$, see \texttt{feedback\_persistent.csv}. All three schedules satisfy the nonincreasing condition used to derive that opportunity model.

Of 1,080 cases, 216 are infeasible at full payment. Across the other 864 cases the constant collects the most in 420, the hyperbola in 252 and the exponential in 192. In 430 cases the two highest deposits differ by at most one percentage point. Counts describe this grid and carry no probability interpretation.

\subsection{Timing experiment}
We use monthly gross input values classified as \texttt{pubkey} in a published Bitcoin query \citep{flows}, from January 2018 through December 2025. We checked the transcription against all 96 published rows without rerunning the query. These amounts total 48,550.20 BTC. The five largest months account for 39.60\%. Inputs may include self-transfers and repeated movement. They supply irregular weights for a timing experiment and cannot identify abandoned value, eligible supply or behavioral responses to a new rule.

At monthly midpoints we fit a constant $q$ and an exponential $2^{-t/L}$ to each hyperbola's total deposits. The log ratio of exponential to hyperbolic rewards is $\log(1+t/T)-t(\log 2)/L$. It starts at zero and is strictly concave. Matching total deposits forces both signs at positive flow dates. Hence the exponential crosses the hyperbola once from above, so the hyperbola collects at least as much cumulatively at each date.

\begin{table}[!tbp]
\centering\renewcommand{\baselinestretch}{1}\small
\caption{Fixed-flow replay of P2PK inputs. Collected and paid are cumulative amounts by month 24 in BTC, rounded to whole units. The reserve pays $1/12$ of its opening balance each month. Mean date is the deposit-weighted month over all 96 months. Each group matches total deposits.}
\label{tab:replay}
\begin{tabular*}{\linewidth}{@{\extracolsep{\fill}}lrrr@{}}
\toprule
Rule & Collected & Paid & Mean date\\
\midrule
\multicolumn{4}{@{}l}{$T=12$, $L=18.93$ months, total 33,142 BTC}\\
Constant & 8,552 & 5,377 & 43.93\\
\rowcolor{sea!8}Hyperbolic & 4,092 & 1,772 & 52.35\\
Exponential & 3,074 & 1,216 & 54.71\\
\midrule
\multicolumn{4}{@{}l}{$T=48$, $L=48.87$ months, total 20,489 BTC}\\
Constant & 5,287 & 3,324 & 43.93\\
\rowcolor{sea!8}Hyperbolic & 1,738 & 686 & 56.10\\
Exponential & 1,412 & 539 & 58.14\\
\bottomrule
\end{tabular*}
\end{table}

At $T=12$ months, cumulative miner receipts under hyperbolic sharing by month 24 exceed those under exponential sharing by 556.59 BTC and fall short of the constant split by 3,605.20 BTC (Table~\ref{tab:replay}). Removing the five largest months, preserving the calendar and rematching budgets reduces the mean collection delay relative to the constant split from 8.42 to 5.16 months. Uniform monthly volume gives 6.17 months. See \texttt{replay.csv} at phase $0.5$.

\section{Numerical checks of the frontier and gap}

\subsection{An independent constrained formulation}
For $F(r)=r$, \texttt{solver\_audit.py} optimizes 48 rewards in $[0,1]$ independently of pooling. For each full prefix of length $k$ within target, impose
\[
 r_{i-1}-r_i-\tfrac b2r_i^2\ge0,\qquad k<i<48.
\]
The first tail reward is free (Proposition~2). Start at $k=1$ for a fixed opening or $0$ otherwise. Constrain simulated states directly.

SciPy SLSQP uses tolerance $10^{-12}$, a 150-iteration limit and analytic derivatives. For $M(x)=(p+qx)(1-x)$ and $l\le i$,
\[
 \frac{\partial X_{i+1}}{\partial r_l}=M(X_l)\prod_{d=l+1}^{i}[1+M'(X_d)r_d] .
\]
Initialize the tail at the constant reward matching the target under depletion, or $.25$ for positive feedback. Keep the best successful solve with maximum violation below $10^{-9}$.

Check Table~2 and both external calendars at $b=q-p$ for $(p,q)=(.02,.12),(.01,.20),(.025,.15)$. Of 486 prefix solves, 480 met both criteria. In all 30 cases the best local solution matched pooled deposits within $10^{-12}$. See \texttt{audit\_solver.csv}.

\paragraph{Prescribed volumes.}
For Table~3 take $p=.05$, $q\in\{0,.10,.15\}$, $b=1/6$, $Y\in\{.25,.50,.75\}$ and $r_0=1$. Solve $X_{48}(T)=Y$ by Brent's method. Check the threshold against $\min_{2\le i\le47}2(r_{i-1}-r_i)/r_i^2$ and evaluate $Y_{\max}$ at the positive root of $T^2+34T-564=0$. Of 97 additional prefix solves, 88 met both criteria. All nine cases matched pooling within $10^{-9}$. The nine unsuccessful runs had $q=0$, $Y=.75$ and $k=1,\ldots,9$ (see \texttt{robust\_pool\_target\_sensitivity.csv}).

\paragraph{Why exactly ten full periods?}
For $q=0$, set $h(x)=x+x^2/12$ on $x\ge0$ and $g=h^{-1}$. With exactly $k$ full periods ($1\le k<48$), $r_k<1$ is free. For $i>k$, Proposition~2 gives $h(r_i)\le r_{i-1}$. Thus $r_i\le w_i$ for
\[
 w_0=\cdots=w_k=1,\qquad w_i=g(w_{i-1})\quad(i>k).
\]
Taking $r_k\uparrow1$ and equality thereafter approaches this envelope. Since settlement increases in each reward, its supremum $V_k=1-\prod_{i=0}^{47}(1-.05w_i)$ increases with $k$ by pointwise comparison. Outward rounding in \texttt{test\_target\_sensitivity.py} verifies $V_9<75\%<V_{10}$ ($74.8997\%$ and $75.8568\%$, respectively). Thus at least ten full periods are necessary. Even allowing $r_k=1$ in the numerical constraints leaves the same upper bound $V_k$, so all nine unsuccessful prefix problems were infeasible.

Theorem~3 fits one optimal block after the fixed opening (dates 1 to 47). Its recursion $r_{i-1}=\min\{1,h(r_i)\}$ implies $r_i\ge g(r_{i-1})$, even at saturation. If $r_{10}=1$, induction gives $r_i\ge w_i$ for $k=10$, forcing settlement of at least $V_{10}>75\%$. This excludes eleven or more full periods. The optimum pays in full exactly on dates 0 to 9.

\subsection{Precision and work}
With monthly depletion, $b=1/6$ and free opening reward, perturb the optimal month-24 state for $Y=.5$ by $0,\pm10^{-14},\pm10^{-11},\pm10^{-7}$ and impose it as a lower bound. The stack used two blocks for positive perturbations and one otherwise. Repeating the perturbations at terminal full capacity instead, the solver rejected excesses of $10^{-11}$ and $10^{-7}$ but accepted $10^{-14}$ under its $2\times10^{-14}$ tolerance. Near this boundary, feasibility must be checked at higher precision if the distinction matters.

For $n=48,192,480,960,1920$, take $p=1-.95^{48/n}$, $q=0$, $b=8/n$ and the progress of $1/(1+4i/n)$ every 12 steps, including the terminal date. The stack used $4,16,40,80,160$ scalar solves. The direct scan used $10,136,820$ on the first three grids. These instances retain every mark. They illustrate the solve counts without estimating wall time. See \texttt{audit\_precision.csv} and \texttt{audit\_scaling.csv}.

\subsection{Funding gap checks}
The separate script \texttt{funding\_gap.py} fits a terminal reward by Brent's method using the backward equality on the free block. It checks robustness, ordering, terminal equality, (A) and (C). For $F(r)=r^\gamma$, the factor multiplying $YE$ in (A) is $[1+\gamma B/(1+\gamma)]/(1+\gamma)$.

In time units of $T$, take $h=1/(12m)$ and $m=1,2,4,12,30,60,120,240,480$. For each grid, use the three linear-response examples in S1, diffusion $M_i=h(.08+.45X)(1-X)$, and the depletion law with $\gamma=.5,2$. Eight additional depletion cases set $b_i$ to zero or $.72$ times the matched requirement for $m=1,12,120,480$.

For 500 random cases (Python seed 761), draw $n$ uniformly from 4 to 84. Rescale independent uniform $[.2,1.8]$ steps to a total drawn uniformly on $[.15,3.5]$. Use $\alpha_i=b_i=2h_i$ for $i\ge1$, $p_i$ uniform on $[.001,.2]$, $q_i$ uniform on $[0,\min(.94-p_i,p_i+2h_i)]$ and a common exponent drawn uniformly from $\{.5,1,2\}$. Alternate free and fixed openings. Across the 562 cases the maximum terminal error was below $10^{-12}$. The results in \texttt{funding\_gap.csv} are fractions of opening value. Very small differences of deposits are sensitive to cancellation.

\refsfile